\documentclass[fleqn,usenatbib]{mnras}

\usepackage{newtxtext,newtxmath}
\usepackage[T1]{fontenc}

\usepackage{graphicx}
\usepackage{amsmath}	
\usepackage{xspace}
\usepackage{multirow,array}
\usepackage{anyfontsize}
\usepackage{comment}

\graphicspath{{./}{figures/}}

\newcommand{\ic}{IC-220303A\xspace{}}
\newcommand{\icfull}{IceCube-220303A\xspace{}}

\newcommand{\Swift}{\textsl{Swift}\xspace}

\newcommand{\Fermi}{\textsl{Fermi}\xspace}

\newcommand{\nus}{\textsl{NuSTAR}\xspace}

\newcommand{\wiseafull}{WISEA\,J175051.31+105645.3\xspace}
\newcommand{\wisea}{W1750\xspace}
\graphicspath{{./}{figures/}}
\title[\icfull\ follow-up]{A radio-quiet Seyfert 2 galaxy as a possible counterpart to IceCube-220303A}

\author[N. Schettino et al.]{
Nur Schettino$^{1,2}$\thanks{E-mail: nur.schettino@fau.de},
Felicia McBride$^{1}$\thanks{E-mail: f.mcbride@bowdoin.edu},
Ava Biasotti$^{1}$,
Alexis Coleiro$^{3}$,
Alessandra Corsi$^{4}$,
\newauthor
Derek B. Fox$^{5,6}$,
Wilder Harwood$^{1,7}$,
Kohta Murase$^{5,6,8,9}$,
Thomas D. Russell$^{10}$,
\\
$^{1}$ Department of Physics and Astronomy, Bowdoin College, College Station 8800, Brunswick, Maine 04011, USA\\
$^{2}$ Dr. Karl Remeis Sternwarte/ECAP at Friedrich-Alexander Universit\"at Erlangen-N\"urnberg, Sternwartstr. 7, 96049 Bamberg, Germany\\
$^{3}$ Université Paris Cité, CNRS, Astroparticule et Cosmologie, F-75013 Paris, France\\
$^{4}$ William H. Miller III Department of Physics and Astronomy, Johns Hopkins University, Baltimore, MD 21218, USA\\
$^{5}$ Department of Astronomy \& Astrophysics, The Pennsylvania State University, University Park, PA 16802, USA\\
$^{6}$ Department of Physics, The Pennsylvania State University, University Park, PA 16802, USA\\
$^{7}$ Department of Physics, Brown University, Providence, RI 02912, USA\\
$^{8}$ Institute for Gravitation and the Cosmos, The Pennsylvania State University, University Park, PA 16802, USA\\
$^{9}$ Center for Gravitational Physics and Quantum Information, Yukawa Institute for Theoretical Physics, Kyoto, Kyoto 606-8502, Japan\\
$^{10}$ INAF, Istituto di Astrofisica Spaziale e Fisica Cosmica, Via U. La Malfa 153, I-90146 Palermo, Italy\\
}

\date{Accepted XXX. Received YYY; in original form ZZZ}

\pubyear{\the\year{}}

\begin{document}
\label{firstpage}
\pagerange{\pageref{firstpage}--\pageref{lastpage}}
\maketitle
\begin{abstract}
High-energy neutrinos are a promising tool for identifying sources of high-energy cosmic rays. As their travel is unaffected by magnetic fields, they are direct tracers of hadronic interactions. High-energy astrophysical neutrinos have been associated with AGN and other sources. We examine \ic, a high-energy neutrino event of likely astrophysical origin, as a promising counterpart for \wiseafull, a radio-quiet AGN and the only viable source within the neutrino's uncertainty region. 
We carried out a multiwavelength follow-up campaign. We provide the first spectroscopic redshift and classification as a Seyfert type 2; we model the galaxy morphology and find it to be a late-type galaxy. We estimate the black hole mass using the M-$\sigma_\ast$ relation. Unusually, we also detect the presence of a relativistic outflow, possibly at a projected size scale of $\sim$8\,kpc. Follow-up \nus, \Swift, and archival data allow us to construct a multiwavelength SED and calculate expected neutrino numbers.
We identify \wiseafull as the most likely counterpart source from a spectral analysis of its expected hadronic emission.
\end{abstract}

\section{Introduction}
\label{sec:intro}
The IceCube Observatory located at the South Pole has detected a flux of astrophysical neutrinos at TeV--PeV energies that are significantly exceeding the rate of atmospheric neutrinos \citep{Aartsen2013,IC2013,Abbasi2026}. 
The emission of very-high energy neutrinos has been predicted for a wider range of sources, 
including jetted active galactic nuclei (AGN) and blazars \citep{Biermann1987,Mannheim1992,Mannheim1993,Rachen1993,Mannheim1995,Atoyan2001,Murase2014}, and the core regions of AGN \citep{Berezinskii1981,Protheroe1983,Stecker1991,Murase2020}. Other possible sources of neutrinos include gamma-ray bursts \citep[GRBs;][]{Paczynski1994,Waxman1997,Vietri1998,Dermer2003} including low-power jetted objects \citep{Murase2006,Gupta2007,Murase2013b,Senno2016}, tidal disruption events \citep[TDEs;][]{Murase2008b,Wang2011,Wang2016,Dai2017,Senno2017,Winter2021}, star-forming galaxies \citep{Loeb2006,Murase2013} and galaxy clusters/groups \citep{Murase2008,Kotera2009,Murase2013}.

The association of neutrino events with astrophysical sources has three major complications. The first is the large uncertainty regions of many detected high-energy neutrinos, which raise the possibility of source confusion. The second issue arises from the contribution of atmospheric neutrinos. Atmospheric neutrinos are created when high-energy cosmic rays impact the atmosphere and must be distinguished from astrophysical neutrinos for the purposes of astrophysical source detection. 
The last caveat is the low detection rate. Any individual candidate source is expected to have a low probability of producing a detectable flux of neutrinos, as we would otherwise expect to see a much larger number of neutrinos from the entire source population(s) \citep{Kreter2020,IC200615A}. For this reason, a neutrino flux cannot be reliably calculated from a single detection \citep{Strotjohann2019}. Besides stacking analyses \citep{stacking2017,stacking22} and catalogue searches, the most useful approaches are population level analyses and emerging patterns. These require detailed follow-up campaigns of many neutrino events in order to identify a large number of likely counterpart sources.
Previous results of cascade events at high ``signalness'' (likelihood of astrophysical neutrino event compared to an atmospheric neutrino) indicated blazars as a possible source population \citep{eb,Kadler2016}. 
Track events have proven a more reliable tool for neutrino follow-up efforts, due to their vastly smaller angular uncertainty regions. Despite its low signalness, the neutrino event IceCube-170922A \citep{txs0506,IC2018,Keivani2018} provided stronger evidence for blazars as a source of neutrinos.

Despite this result, stacking analyses have strongly constrained the possible contribution from \Fermi/LAT blazars, indicating a low-likelihood that they are the dominant source of astrophysical IceCube neutrinos \citep{stacking2017,Yuan2020,stacking22}. Independently, multimessenger analyses on the extragalactic neutrino and gamma-ray backgrounds have indicated the existence of a population of gamma-ray hidden neutrino sources \citep{Murase2016}. 
The compact, magnetized corona of AGNs was proposed as a promising site for high-energy neutrino production, where the coronal X-rays suppress GeV-TeV $\gamma$-ray emission through electron-positron pair production, while neutrinos and MeV $\gamma$ rays escape \citep{Murase2020,Murase2026}. 
On the other hand, GeV or high-energy gamma rays naturally come from outer regions. Although these are often attributed to the starburst component \citep{Eichmann2022,Ajello2023}, outflows including the disk-driven wind  \citep{Inoue2022} and the radio jet \citep{Salvatore2024} may give a relevant contribution to the observed $\gamma$ rays. 

The contribution of a neutrino signal from Seyfert galaxies has greatly been strengthened by the significant detection of a signal in the direction of NGC\,1068 \citep{ngc1068}. NGC 1068, a well-known Seyfert, exhibits a weak jet in the radio band \citep{ngc-radio0,ngc-radio1,ngc-radio2}, but multimessenger data suggest that the emission region is likely to be more compact, $\lesssim15-70$ Schwarzschild radii \citep{Murase2022,Das2024,Das2026}. 
More recently, Seyfert galaxies have emerged as likely neutrino emitters due to their associations with neutrino signals: \citep{ic190331a, Neronov2024,Sommani2025, IceCube2025b,IceCube2025a,IceCube2026a,IC2026}. Recent results also report additional associations with blazars and Seyfert-type galaxies \citep{Ji2025,IC200615A}. 

The coronal model predicts that the neutrino luminosity correlates with the intrinsic X-ray luminosity \citep{Murase2020,Murase2026} so that X-ray emission can be regarded as a valuable tracer for potential hadronic emissions. We stress that the predicted relationship is tighter than that of blazars because accelerated protons are depleted in the vicinity of black holes.   
We examine the AGN \wiseafull (hereafter abbreviated as \wisea) as a potential source for \ic, a high-energy neutrino with a 76 per cent signalness. \wisea was the only viable source found in \ic’s uncertainty region, and follow-up \nus and \Swift X-ray data were used to construct a multi-messenger SED through which the AGN’s potential neutrino flux was calculated. Finding a link between \ic\ and \wisea may help us to better understand what processes can accelerate cosmic rays to extreme energies and learn more about hadronic processes in jetted and unjetted AGN. 
In Section 2, we present follow-up \Swift/XRT, \Swift/UVOT, \nus, VLA, and VLT observations. Section 3 outlines the methods used to compile the multiwavelength SED, as well as the calculations involved in finding a neutrino flux from an electromagnetic energy flux. Section 4 presents results for the multiwavelength campaign, including detailed analyses of the radio, optical, and X-ray data, as well as calculations for neutrino numbers and associated Poisson probabilities. Section 5 summarizes our results.\\

We assume a $\Lambda$CDM cosmology with $\Omega_{\mathrm{m}}=0.3$, $\Lambda=0.7$,
$H_0=70$\,km\,s$^{-1}$\,Mpc$^{-1}$ \citep{Beringer2012}.
All coordinates are given with a J2000.0 equinox.

\section{Observations and Data Reduction}
\label{sec:obs}
\subsection{IceCube Detection}
\label{subsec:2ic}
On March 3, 2022, the IceCube Neutrino Observatory detected a track-like high-energy neutrino event with a high probability of being astrophysical, originating at right ascension $\alpha_{\mathrm{J}2000.0}$ = $267\fdg8$ and declination
$\delta_{\mathrm{J}2000.0}=11\fdg4199$.
It was well-localized with a 90 per cent uncertainty of 70.79\,arcmin, and a 50 per cent uncertainty of 41.99\,arcmin. The deposited energy was measured at 398\,TeV, which corresponds to a signalness of 76 per cent \citep{GCN_IC}. 
While IceCat-1 \citep{icecat1} only lists events up to 2020, the online version\footnote{\url{https://dataverse.harvard.edu/file.xhtml?fileId=7502710\&version=4.0}} lists the 90\% uncertainty position of \ic as $\alpha_{\mathrm{J}2000.0}$ = $267\fdg8^{+1.49}_{-1.14}$ and	$\delta_{\mathrm{J}2000.0}= 11\fdg42^{+1.06}_{-0.84}$. This encloses an area of 4.1\,deg$^2$.

A follow-up analysis by IceCube detected no significant neutrino excess consistent with the position of IceCube-220303A \citep{GCN_IC2}. Overall, its moderately high signalness and moderately low positional uncertainty make it a promising candidate for multiwavelength follow-up observations. 

\subsection{\Swift/XRT}
\label{subsec:xrt}
\begin{figure}
    \centering
    \includegraphics[width=\linewidth]{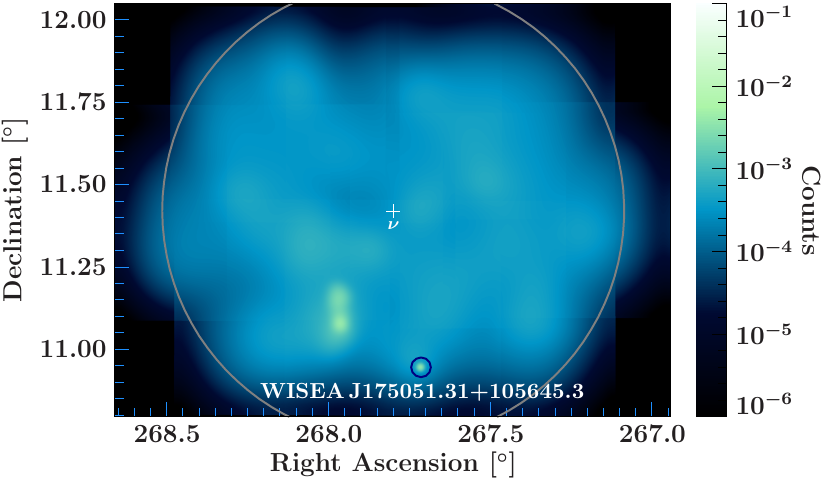}
    \caption{\Swift/XRT 10-point tiling with adaptive smoothing. Only one source is detected, indicated by the black circle. The central "+" symbol indicates the best-fit neutrino event position, and the large white circle indicates the 50 per cent uncertainty region. The south-east observation is affected by an increased background due to Earth's limb, causing the bright extended spots.}
    \label{fig:xrt-mosaic-smooth}
\end{figure}

\begin{figure}
    \centering
    \includegraphics[width=\linewidth]{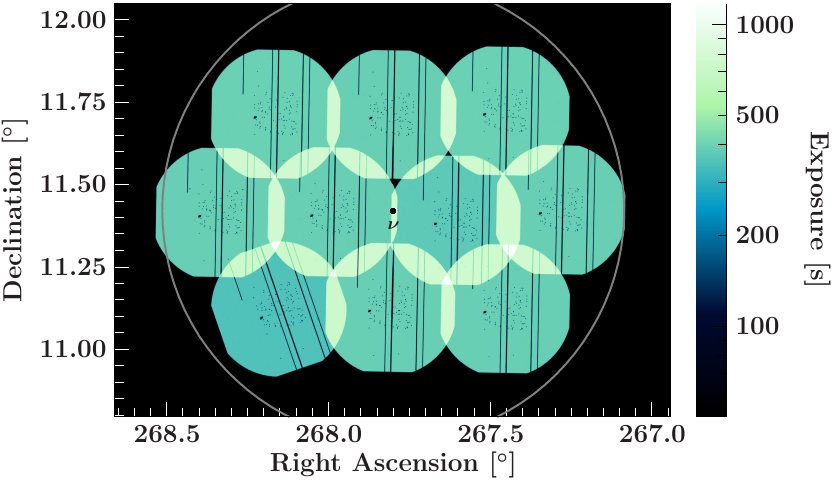}
    \caption{\Swift/XRT exposure map of the 10-point tiling observations covering a total area of 1.12\,deg$^2$. The large white circle indicates the 50 per cent uncertainty region of the neutrino event.}
    \label{fig:exposure-mosaic}
\end{figure}

\begin{figure}
    \centering
\includegraphics[width=\linewidth]{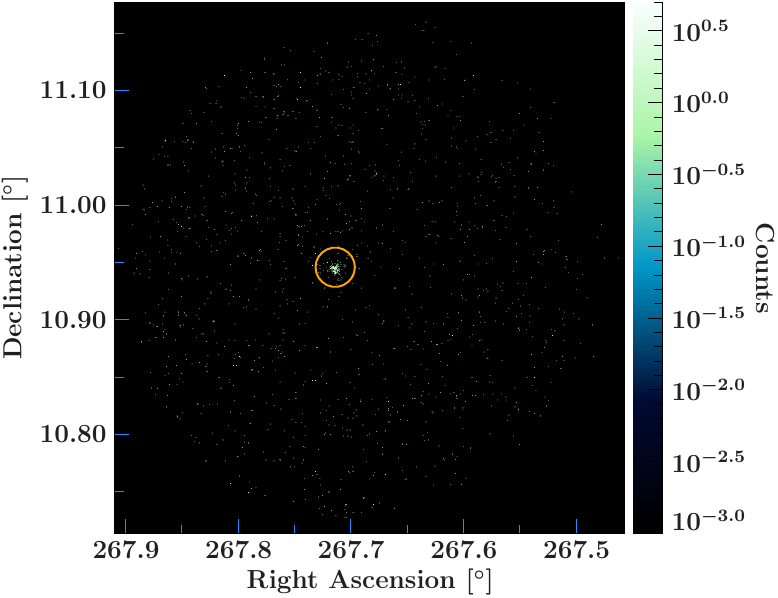}
    \caption{The 2023 \Swift/XRT observation of \wisea. The orange circle indicates the position of \wisea. No other source is detected within the field of view.}
    \label{fig:xrt-followup23}
\end{figure}

Following the IceCube event detection, we obtained a 10-point tiling observation with the \textsl{Neil Gehrels Swift Observatory} \citep{swift}. These observations were taken as a part of the Astrophysical Multimessenger Observatory Network (AMON)\footnote{\url{https://www.amon.psu.edu/}} effort \citep{amon,amon-alerts}.
The \Swift/XRT observations covered 1.12\,deg$^2$, while the slightly smaller field-of-view of UVOT covered 0.78\,deg$^2$ \citep{GCN_XRT}.
The total 90 and 50 per cent uncertainty region areas of the neutrino event are $4.37$ deg$^2$ and $1.53$\,deg$^2$ \citep{GCN_IC}; the XRT tiling covers $\sim 25$ and $\sim 73$ per cent, respectively (see Figs.~\ref{fig:xrt-mosaic-smooth} -- \ref{fig:uvot-mosaic}). Using the IceCat-1 positions, the 90\% uncertainty area is $4.1$\,deg$^2$ (see Sect.~\ref{subsec:2ic}), XRT tiling covers 27\% of the uncertainty region.
We identified one candidate source at $\alpha_{\mathrm{J}2000.0} = 267\fdg715$, $\delta_{\mathrm{J}2000.0}=10\fdg947$.
This X-ray bright counterpart is consistent with the known AGN, \wisea.
Initial observations were performed 2022-03-04, between 00:22 and 02:25 UTC, one additional 3000\,s exposure was completed 2023-06-20 between 00:50 and 16:40 UTC.

We analysed the data using \texttt{xrtpipeline} from the  HEASoft package to apply the newest calibration \citep[HEASoft V.6.35.1;][]{heasoft}.
We generated images with \texttt{ximage}. The 10-point tiling is shown in Fig.~\ref{fig:xrt-mosaic-smooth} and the corresponding exposure map is shown in Fig.~\ref{fig:exposure-mosaic}. 
\wisea was detected in Observation ID 00015059001 (and in the follow-up observation with ID 00016079001).
For \wisea, we defined the source and background regions as a circular region (radius of 47.146 arcsec) and annular region (radii of 113.151 and 176.798 arcsec), respectively, with both centred on the source coordinates (Sect.~\ref{subsec:wise}). Then, we extracted spectra with \texttt{xrtextract}. These regions were used for both the 2022 and the 2023 observations. The 2023 observation is shown in Fig.~\ref{fig:xrt-followup23}.
The \Swift/XRT images are mostly dominated by individual background photons, which makes it difficult to identify sources. We use \texttt{ximage} to identify any source with a signal-to-noise ratio exceeding 3; only one source was found.
For displaying purposes, we apply the \texttt{csmooth} adaptive smoothing algorithm to the individual exposures, convolving each individual image with a Gaussian kernel with a minimum signal-to-noise ratio of 2.5 \citep[ciao v. 4.17.0;][]{ciao,ciao2} with the smoothing set to the image size. The individual exposures are combined into a mosaic and shown in Fig.~\ref{fig:xrt-mosaic-smooth}. The south-eastern exposure shows an increased background due to contributions from the Earth's limb. Only one source is detected significantly, \wisea.
The XRT exposure map is shown in Fig.~\ref{fig:exposure-mosaic}.
Neutrino counterpart candidates outside the XRT field-of-view are discussed in Sect.~\ref{subsec:other-sources}.

In order to obtain flux variability information, as well as UV flux information for \wisea, a subsequent \Swift observation took place in 2023. The 2023 \Swift observation was centred on the source, allowing us to obtain 3-filter UV fluxes with UVOT as well as a more detailed X-ray spectrum with XRT.
The XRT image is shown in Fig.~\ref{fig:xrt-followup23}.

\subsection{\Swift/UVOT}
\label{subsec:uvot}
\begin{figure}
    \centering
    \includegraphics[width=\linewidth]{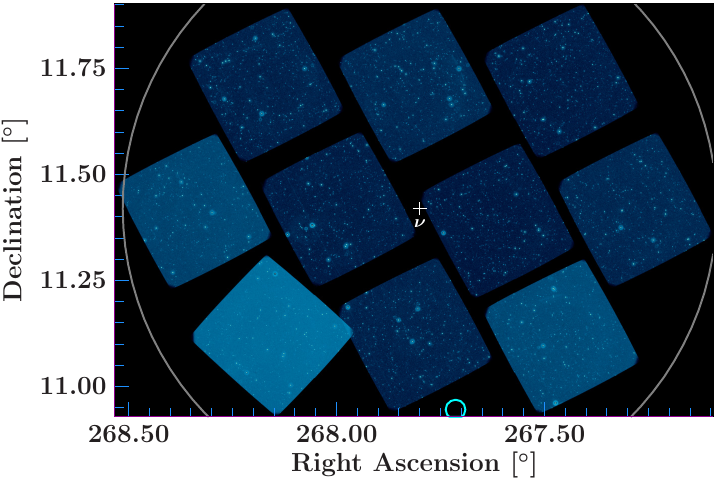}
    \caption{The \Swift/UVOT 10-point tiling observation mosaic. Due to the smaller field-of-view of UVOT, there are gaps in between tiles. The location of \wisea is shown with a cyan-coloured circle, and was not covered by the initial observation. The large white circle indicates the 50 per cent uncertainty region of the neutrino event.}
    \label{fig:uvot-mosaic}
\end{figure}

\begin{figure*}
    \centering
    \includegraphics[width=0.8\linewidth]{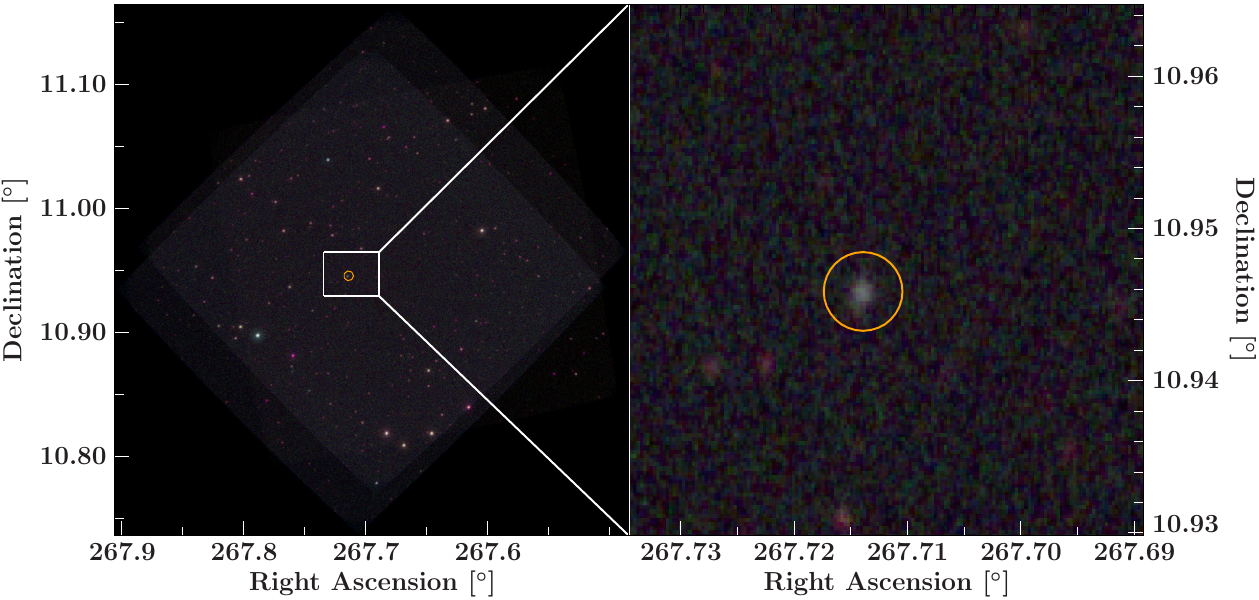}
    \caption{The 2023 \Swift/UVOT observation of \wisea in a false colour image. The W1 filter is displayed in red, M2 as green, and the W2 filter as blue. The right panel shows a zoomed in section of the entire observation. There are weak indications of an extent in this observation.
    }
    \label{fig:uvot-followup23}
\end{figure*}

Simultaneous observations with the UltraViolet-Optical Telescope (UVOT) aboard \Swift produced an identical 10-point tiling observation \citep{uvot}. All 10 observations were performed in the U filter band, with an average exposure of 378\,s. The mosaic with all 10 tiles is shown in Fig.~\ref{fig:uvot-mosaic}. Due to its smaller field-of-view, there are gaps in the spatial coverage between observing tiles. \wisea was not covered in the initial observation.
The 2023 follow-up observation (ID 00016079001) was centred on \wisea. All three UV filters were used to obtain UVOT data with exposures of 898.6\,s (W1), 1131.2\,s (M2), and 1131.2\,s (W2). 
Data were extracted using \texttt{uvotimsum} and \texttt{uvot2pha} with a 5 arcsec region centred on the source position (Sect.~\ref{subsec:wise}) and a background annulus centred on the same coordinates with radii of 25 and 50 arcsec.
The UVOT image was taken in three filters and allowed us to create a false colour image (see Fig.~\ref{fig:uvot-followup23}).
In UVOT, the source shows some extension from the North-West to South-East direction. This is consistent with a contribution from the host galaxy. Fluxes for the multiwavelength SED were extracted using the central 5 arcsec.
The dominant source in the optical/UV are foreground stars unrelated to the neutrino event. The UVOT mosaic is therefore not used for identifying any additional neutrino source candidates.
The UVOT tiling covers 0.78\,deg$^2$, which corresponds to $\sim 18$ and $\sim 51$ per cent of the 90 and 50 per cent neutrino uncertainty regions, respectively.

\subsection{\nus}
\label{subsec:nustar}
After identifying \wisea as the only X-ray bright source detected in the \Swift/XRT tiling observations, we triggered a \nus observation \citep{nustar}. The observation was crucial, as the initial \Swift tiling observation detected \wisea at only 7 total counts, making a robust determination of the flux and spectral shape impossible.
The \nus observation was performed 2022-03-05 01:25:11 to 2022-03-06 01:20:00 UTC with observation ID 80701610002, only two days after the neutrino event.
The data were extracted using \texttt{nupipeline} to apply the most recent calibration. Data extraction for focal planes A and B used a circular region centred on \wisea's coordinates (Sect.~\ref{subsec:wise}) with a radius of 76.145 arcsec. A circular background region was centred on $\alpha_{\mathrm{J}2000.0} =267\fdg7696$ and $\delta_{\mathrm{J}2000.0}=11\fdg02972$ with a radius of 235.114 arcsec.
Then, \texttt{nuproducts} was used to obtain spectral products.

\subsection{VLA data}
\label{subsec:vla-analysis}
Following the promising neutrino event detection, we requested follow-up of \wisea with the Karl G. Jansky Very Large Array \citep[VLA;][]{vla}. These were completed in 2024 as part of program 24A-043 (PI: Schettino). A C-band observation took place 2024-05-08 11:03:03 to 12:02:52 UT, centred at 5.5\,GHz with 2\,GHz of bandwidth. The initial analysis confirmed a radio detection of the source. As such, multi-band follow-up observations were requested. Ku, S, and X-band observations were performed between 2024-08-21 00:58:31 and 02:58:06 UT, centred at 3, 9, and 14.5\,GHz, respectively, with 2\,GHz of bandwidth at each central frequency. For both the May and August observing time periods, the Array was in a B configuration\footnote{\url{https://public.nrao.edu/vla-configurations/}}. Calibration was carried out using the VLA pipeline within the Common Astronomy Software Package \citep[\textsc{CASA}, version 6.5.4.9;][]{casanew}. Data were manually inspected before being imaged following standard procedures within \textsc{CASA}. To measure the flux density we took the peak pixel at the source position with the 1-sigma errors taken as the image noise in a nearby source-free region of the sky. The source position was measured by fitting an asymmetric Gaussian at the source position, with the full-width-at-half-maximum set to the clean beam size. Reported errors on the source position are 10 per cent of the beam size.

\subsection{VLT data}
\label{subsec:vlt-analysis}

Spectroscopy of \wisea was obtained with
the X-shooter spectrograph~\citep{Vernet2011} of the Very Large
Telescope (VLT) at the ESO Paranal Observatory on 3-4 September 2025. 
X-Shooter is a medium-resolution echelle spectrograph that simultaneously covers the ultraviolet, visible, and near-infrared wavelength ranges (approximately 300-2500 nm) through its three independent arms (UVB, VIS, and NIR), providing continuous spectral coverage in a single exposure. The observations were carried out as part of the program ID 115.27XN.001 (PI Coleiro), using slit widths of 1.0, 0.9 and 0.9 arcsec respectively for UVB/VIS/NIR arms. Individual exposures were obtained following a nodding observing strategy to optimize sky subtraction, resulting in a total on-source integration time of 1h 16min. Standard calibration frames, including bias, dark, flat-field, and wavelength calibration exposures, were acquired within the ESO calibration plan, while spectrophotometric and telluric standard stars observed close in time and airmass to the science targets were used for flux calibration and correction of atmospheric absorption features. Data reduction was performed using the ESO X-Shooter pipeline yielding fully calibrated one-dimensional spectra covering the full X-Shooter wavelength range.

\subsection{Archival Data}
\label{subsec:archival-analysis}
We include archival multiwavelength data in the SED (see Fig.~\ref{fig:sed}), where appropriate. Additionally, we identify the catalogues in which \wisea is listed and describe its properties in Sects.~\ref{subsec:source-conf} through \ref{subsec:host}. We note that the neutrino event was in the Eastern Galactic Hemisphere, and therefore not covered by the publicly available eROSITA data \citep{eRASS1}.
Data from 2MASS \citep{2MASS} and ALLWISE \citep{wise,allwise} were added to the SED for display purposes. As these were taken non-simultaneously, they are excluded from fitting in Sect.~\ref{subsec:sed-res}.

\section{Methods}
\label{sec:methods}
\subsection{Optical data and host galaxy}
\label{subsec:methods-optical}
The \Swift/UVOT data (see Fig.~\ref{fig:uvot-followup23}) showed hints of an extended source for \wisea. Archival Pan-STARRS images confirmed the detection of a host galaxy.
We fit the galaxy profile using GALFIT (v. 3.0.5) to analyse the galaxy morphology \citep[see Sect.~\ref{subsec:host}; ][]{galfit,galfit2}.

\subsection{Multiwavelength Analysis}
\label{subsec:methods-mwl}
In this section, we describe how multiwavelength data were combined into one spectral energy distribution (SED).
X-ray detectors can detect individual photons with high angular precision as well as good energy resolution.
Generally, broadband SEDs are displayed in a $\nu F_\nu$-representation.
Because the instrumental response (ARF and RMF) redistributes photon energies across detector channels \citep{xrt-rmf,nustar-cal}, the incident spectrum cannot be recovered unambiguously by converting counts to flux \citep[``unfolding'';][]{Nowak2005}. A better, model-independent treatment forward-folds the model in detector space. A flux spectrum can then be generated for a $\nu F_\nu$-representation \citep{unfold}.
We apply a forward-folding approach to our modelling, both for X-ray spectra as well as the multiwavelength SED. Data provided in a flux format were assigned a diagonal matrix. For details see \citet{Krauss2016}. 

We use the weighted average centred on the source positions for the calculation of appropriate equivalent neutral hydrogen columns \citep{HI4PI}. For \wisea, we use $N_\mathrm{H}=1.03\times 10^{21}\,$cm$^{-2}$, with a frozen absorption value. 

\subsection{Deabsorption of X-ray data}
\label{subsec:deabs}
We can model the photoelectric absorption in the X-ray band by the interstellar medium of the Galaxy with the \texttt{tbabs} model \citep{Wilms2000}. We apply the \texttt{wilm} abundances \citep{Wilms2000} and the \texttt{vern} cross-sections \citep{Verner1996}. As we use a forward-folding approach, the redistribution of energies by the detector is taken into account. When showing a deabsorbed spectrum as part of e.g., a multiwavelength SED, this redistribution has to be taken into account. Showing the mathematical fit function and using it to correct for absorption in specific bands leads to small errors due to the redistribution of photon energies (described in the RMF), which can lead to a mismatch between the data/model shown and the residuals.
To obtain a correction factor for each bin, we use the folded model flux excluding the absorption; this accounts for the redistribution of energies, but provides a deabsorbed flux value. This model value is then compared to the absorbed model flux. 
The observed data bin is then corrected for this factor. This produces a matching residual and data/model plot. However, in this approach the deabsorbed data is model dependent, i.e., if the model does not adequately describe the data, the de-absorbed flux value shown in the figure is incorrect.
We emphasize that the deabsorption is for display purposes only and does not affect the modelling parameters or fit statistics.
The SED is shown in Fig.~\ref{fig:sed}.

\subsection{Hadronic Processes and Neutrino Numbers}
\label{subsec:neutrino-spec}
We address the question of whether \wisea is the source of the neutrino event \ic\ by analysing the SED to estimate the number of detectable neutrinos based on its high-energy flux.
Protons accelerated near the central engine interact with low-energy photons (e.g., from the accretion disk) to produce pions, which decay, producing cascades which generate both neutrinos and electromagnetic emission, the latter of which is expected to be observable in the X- and $\gamma$-rays. 
This connects the bolometric high-energy photon flux to the expected neutrino flux. We start by assuming that the entire high-energy emission (high-energy peak of the SED) originates from hadronic processes and then apply a reasonable scaling factor to account for the dominant leptonic processes (see Sect.~\ref{subsec:scaling}).
From Monte-Carlo simulations, we know that the photon energy flux matches the expected neutrino energy flux \citep{Muecke2000}. Assuming a  powerlaw spectrum for the neutrino, we then obtain the total expected number of neutrinos,
\begin{equation}
    N_\nu = \sum_{E_{\nu,i}=E_{\mathrm{min}}}^{E_{\mathrm{max}}} \dfrac{C\cdot T}{2-\Gamma_\nu} \cdot A_{\mathrm{eff}}(E_{\nu,i})\cdot \left(E^{2-\Gamma_\nu}_{\mathrm{max}}-E^{2-\Gamma_\nu}_{\mathrm{min}}\right)~~,
\end{equation}
where $i$ are the individual energy bins in the IceCube effective area $A_{\mathrm{eff}}$, $T$ is the total time observed by IceCube, and $\Gamma_\nu$ is the photon index of the neutrino spectrum. The normalization constant $C$ is given by
\begin{equation}
    C=\dfrac{\Phi_\gamma (3-\Gamma_\nu)}{\left(E^{3-\Gamma_\nu}_{\mathrm{max}} - E^{3-\Gamma_\nu}_{\mathrm{min}}\right)}~,
\end{equation}
where $\Phi_\gamma$ is the total integrated photon energy flux of the high-energy peak.
These equations and their derivation are shown by \citet{IC200615A} as Eqs.~4 and 8, in Sect.~3.3, based on initial calculations by \citet{eb,Kadler2016}, and \citet{Krauss2018}.

\subsection{Neutrino number scaling factor}
\label{subsec:scaling}
The approach in Sect.~\ref{subsec:neutrino-spec} starts with the assumption that the entire high-energy photon flux originates from hadronic processes. 
We know that this cannot be the case for AGN, as that would require the detection of vastly larger numbers of neutrinos by IceCube, unless individual sources are drastically more hadronic than others, for which there is no evidence in the SEDs in the form of proton-synchrotron bumps or clear signatures at very high energies. 
In particular results from the IceCube Collaboration show that blazars specifically cannot contribute strongly to the observed neutrinos \citep{stacking2017,stacking22}. 
No strong constraint for radio-quiet AGN exists at this point. However, modelling of radio-quiet AGN has shown that the X-ray emission is thought to originate from the central corona, specifically Inverse Compton upscattering of photons in a hot magnetically dominated area \citep[e.g.,][]{Laha2025}. See Sect.~3.4 by \citet{IC200615A} for a detailed discussion of additional aspects that affect the scaling factor.
\citet{Krauss2018} calculated the maximum scaling factors for blazars, i.e., a maximum of 7.9 per cent of the high-energy photon emission can be of hadronic origin. 
This assumes a consistent average ``hadronicness'' of blazars, i.e., similar fractions of leptonic and hadronic processes among all blazars, which remains unclear.
No such constraints exist for radio-quiet AGN due to the lack of population and stacking analyses.
We apply an optimistic scaling factor of 10 per cent in order to estimate a more realistic number of expected neutrinos for this source. We expect these numbers to be $N_{\nu}<1$. 
If each radio-quiet AGN would have an expected number $\sim 1$, we would expect to detect a much larger number of neutrinos. Due to the detected low number of neutrinos, it is not expected that short-term flaring would strongly affect the probability of detecting a neutrino event \citep{Kreter2020}.

\section{Results}
\label{sec:results}

Sect.~\ref{subsec:xrt} describes our follow-up strategy using \Swift observations after the initial neutrino event detection and alert sent out via GCN \citep{GCN_IC}. A 10-point tiling observation covers $\sim$ 25 per cent of the 90 per cent confidence uncertainty region and 73 per cent of the 50 per cent confidence region. Our initial findings were released online \citep{GCN_XRT}, with the detection of only one X-ray bright source, the candidate counterpart, \wisea.
In the following subsections, we discuss \wisea and its properties. We initially performed follow-up observations with \nus and \Swift, but expanded the follow-up to VLT, VLA and archival data. We present our results, including the first spectroscopic redshift for the neutrino candidate \wisea, and a classification of the AGN nucleus and host galaxy morphology based on multiwavelength data. We also investigate additional known sources in the full 90 per cent uncertainty confidence region in Sect.~\ref{subsec:other-sources}. 

\subsection{The candidate counterpart, \wisea}
\label{subsec:wise}
First, we discuss the X-ray bright source identified by \Swift/XRT and the archival information available.

\wisea is located at coordinates $\alpha_{\mathrm{J}2000.0} = 267\fdg713796$, $\delta_{\mathrm{J}2000.0}=10\fdg945942$ \citep{wise}. Its literature redshift is $z=0.066165$ \citep{mass_z}, which was determined photometrically. We provide a corrected, spectroscopic redshift in Sect.~\ref{subsec:vlt-results}.
The source is consistent with the source 2MASX\,J17505136+1056450 and Gaia DR3\,4489754546893393920, as well as CGMW\,5-44.
The source has not always been associated with these counterparts, possibly due to a foreground contaminating star in the vicinity (see Sect.~\ref{subsec:source-conf}). No archival source lists a firm classification beyond ``galaxy''.

With the lack of existing information, the X-ray detection indicates a likely active nucleus in the galaxy. The following section investigates the X-ray spectrum and variability.

\subsection{X-ray spectral analysis and variability}
\label{subsec:nus-followup}
\begin{figure}
    \centering
    \includegraphics[width=\linewidth]{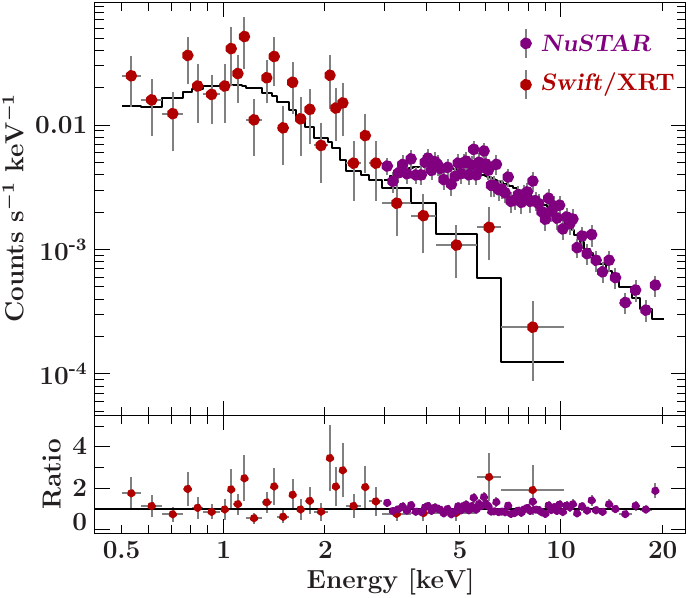}
    \caption{X-ray spectrum of the 2022 \nus and the 2023 \Swift/XRT observation. Both datasets are fitted with an absorbed powerlaw.}
    \label{fig:xray-spec}
\end{figure}

We requested \nus observations, which were performed two days after the initial neutrino event. Their analysis is described in Sect.~\ref{subsec:nustar} and ~\ref{subsec:xrt}. \Swift/XRT data were taken in 2022 and in 2023. The 2022 \nus and 2023 \Swift/XRT data are shown in Fig.~\ref{fig:xray-spec}.
We fitted the X-ray data with an absorbed powerlaw; Table~\ref{tab:xray-fit} lists the fit parameters and statistics. We note that the X-ray data were not sufficiently high in SNR to  distinguish between alternative models; a collisionally ionized emission model (\texttt{apec}) is able to describe the data equally well.
\begin{table}
    \centering
    \begin{tabular}{c|lll}
         Parameter & \nus 2022 & XRT 2023 & XRT 2022\\
         \hline
         $N~[10^{-4}]$ & $4.8^{+0.8}_{-0.7}$ & $4.2^{+0.9}_{-0.8}$  \\
         $\Gamma$ & $1.83\pm0.08$ & $1.72\pm0.24$ & 1.8\\
         $F_{2-10\mathrm{keV}}$ & $1.60\pm0.06$ & $1.69^{+0.26}_{-0.24}$ & $0.43\pm 0.17$\\
         $[10^{-12}$\,erg\,s$^{-1}$\,cm$^{-2}]$ & \\
         $C$  & 310.55 & 29.12 \\
         $C$/d.o.f. & 0.9298 & 1.079\\
    \end{tabular}
    \caption{X-ray fit parameters for the \nus and 2023 \Swift/XRT observation. The third column compares the flux estimate for the initial XRT observation as part of the tiling, assuming a photon index $\Gamma=1.8$. The rows list the fit parameters, including the normalization, photon index, 2--10\,keV integrated energy flux, the $C$-stat value as well as the $C$/degrees of freedom value. The 2022 tiling observation could only provide a flux estimate with a fixed photon index, due to the lack of detected photons.}
    \label{tab:xray-fit}
\end{table}

As the 2022 data was part of a mosaic, where each tile was observed with short exposures, the spectrum cannot be accurately determined and the flux cannot be well-constrained. We assume a photon index of 1.8 and use the detected count rate to obtain a flux estimate.
The \nus observation took place only 2 days after the neutrino event (for details see Sect.~\ref{subsec:nustar}). \nus and the 2023 \Swift/XRT observations were able to constrain the spectral parameters, indicating similar flux levels and spectral indices. This was the first clue that the source was unlikely to be a highly variable AGN, such as a blazar. \Fermi/LAT follow-up observations did not detect any known or new $\gamma$-ray source in the uncertainty region of the neutrino event \citep{gcn_fermi}, which supported the initial assumption that the X-ray source is not a blazar.
The SNR was not sufficiently high to distinguish between a simple absorbed powerlaw and other models such as collisional ionization components (e.g., apec).

\subsection{Optical spectroscopy}
\label{subsec:vlt-results}
\begin{figure}
    \centering
    \includegraphics[width=\linewidth]{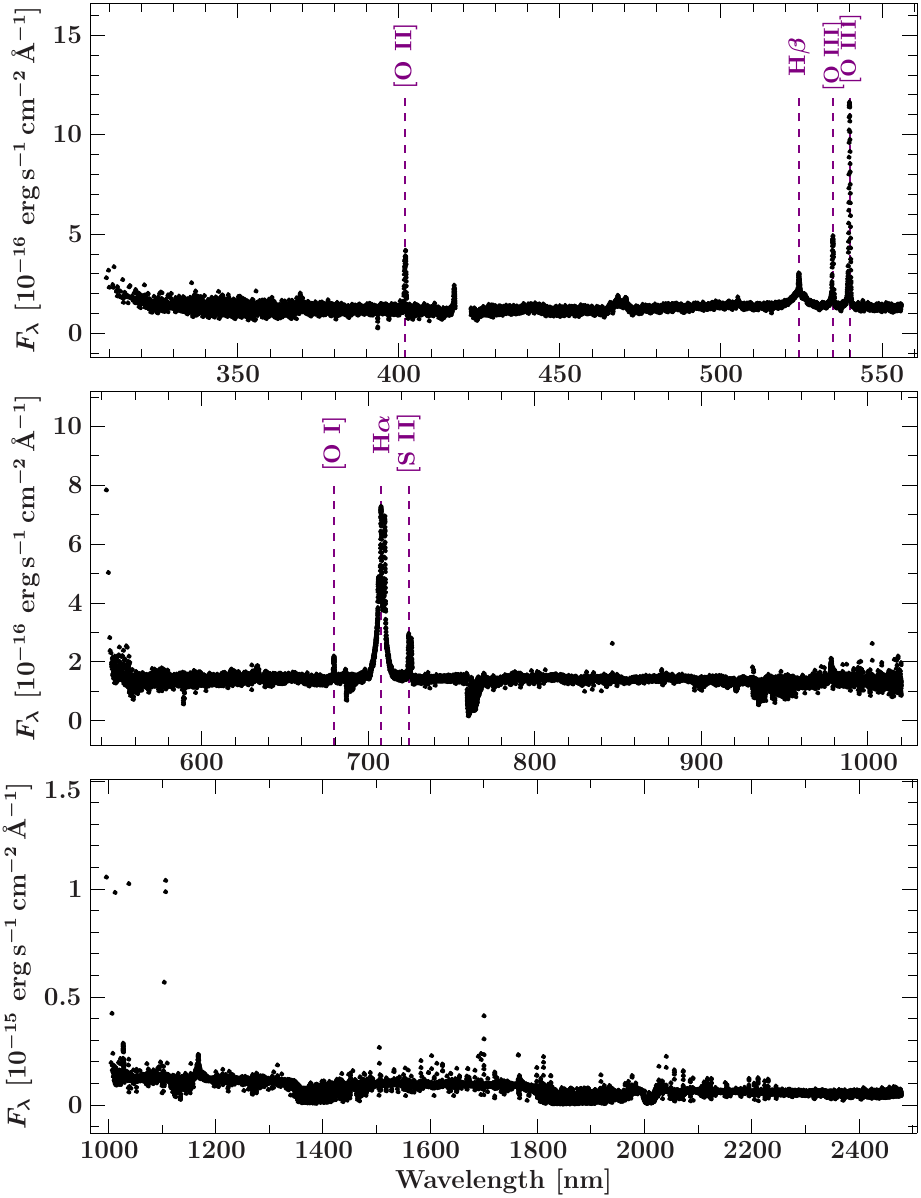}
    \caption{VLT/X-Shooter spectrum of \wisea. Emission line identifications are shown with purple dashed lines. Telluric lines in the near IR band have not been removed.}
    \label{fig:vlt-spec}
\end{figure}
With the VLT/X-Shooter, we were able to obtain an optical spectrum of \wisea.
The resulting data are shown in Fig.~\ref{fig:vlt-spec}. The spectrum shows a generally flat continuum with narrow emission lines such as $[\ion{O}{ii}]$ and $[\ion{O}{iii}]$, as well as H$\alpha$, and H$\beta$.
Based on the lack of broad emission lines, we classify it as a Seyfert type 2 galaxy.

\subsubsection{Redshift determination}
\begin{figure*}
    \centering
    \includegraphics[width=0.31\linewidth]{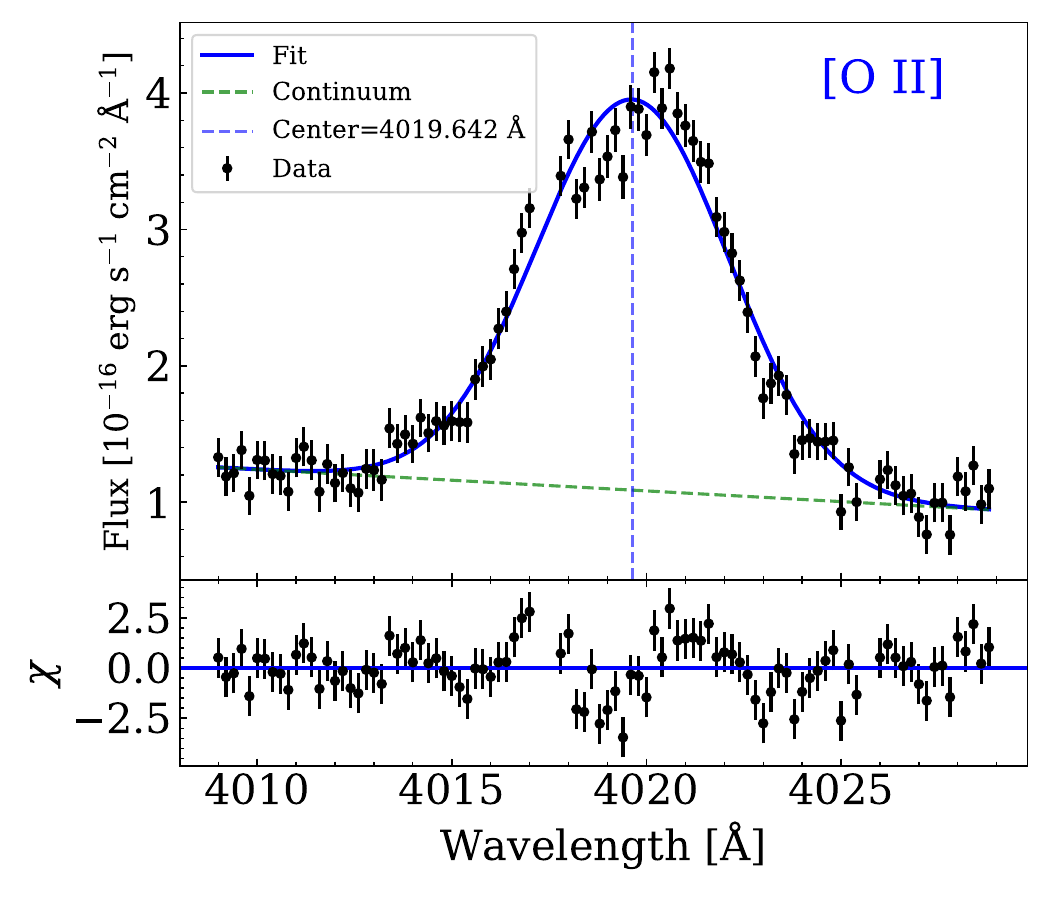}~~
    \includegraphics[width=0.31\linewidth]{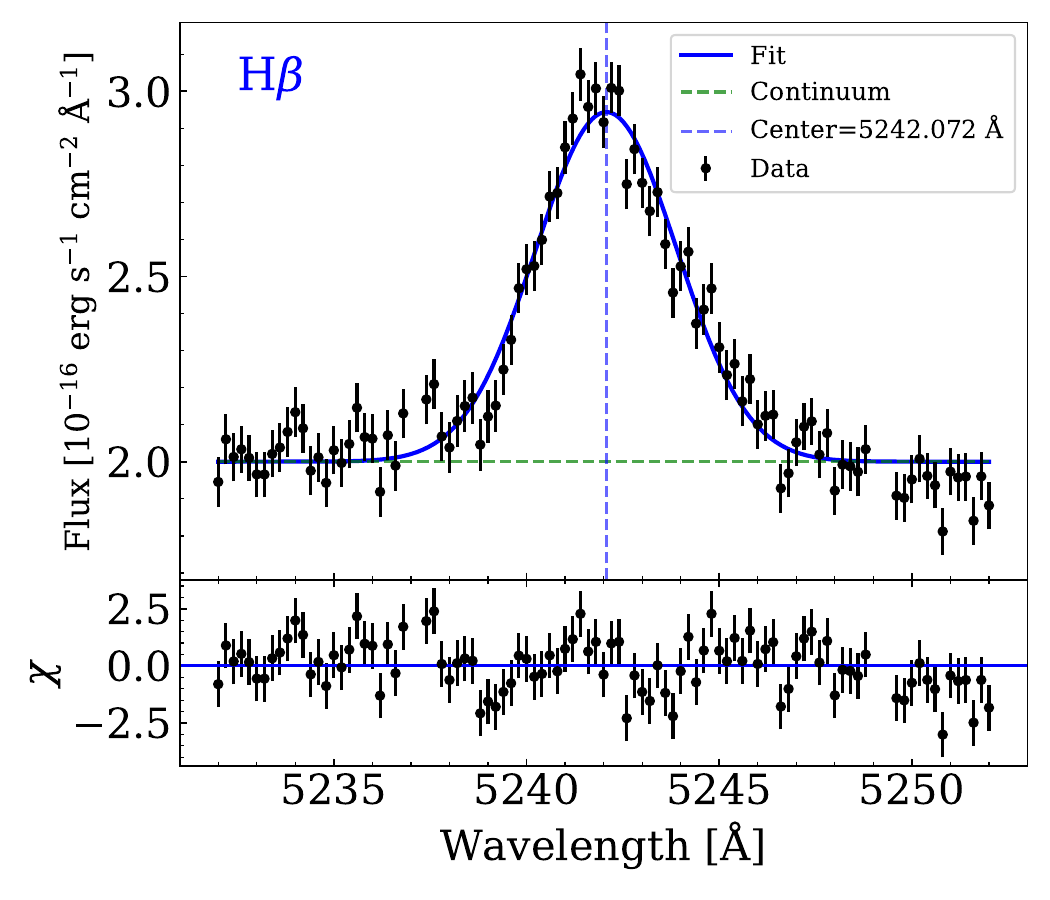}~~
    \includegraphics[width=0.31\linewidth]{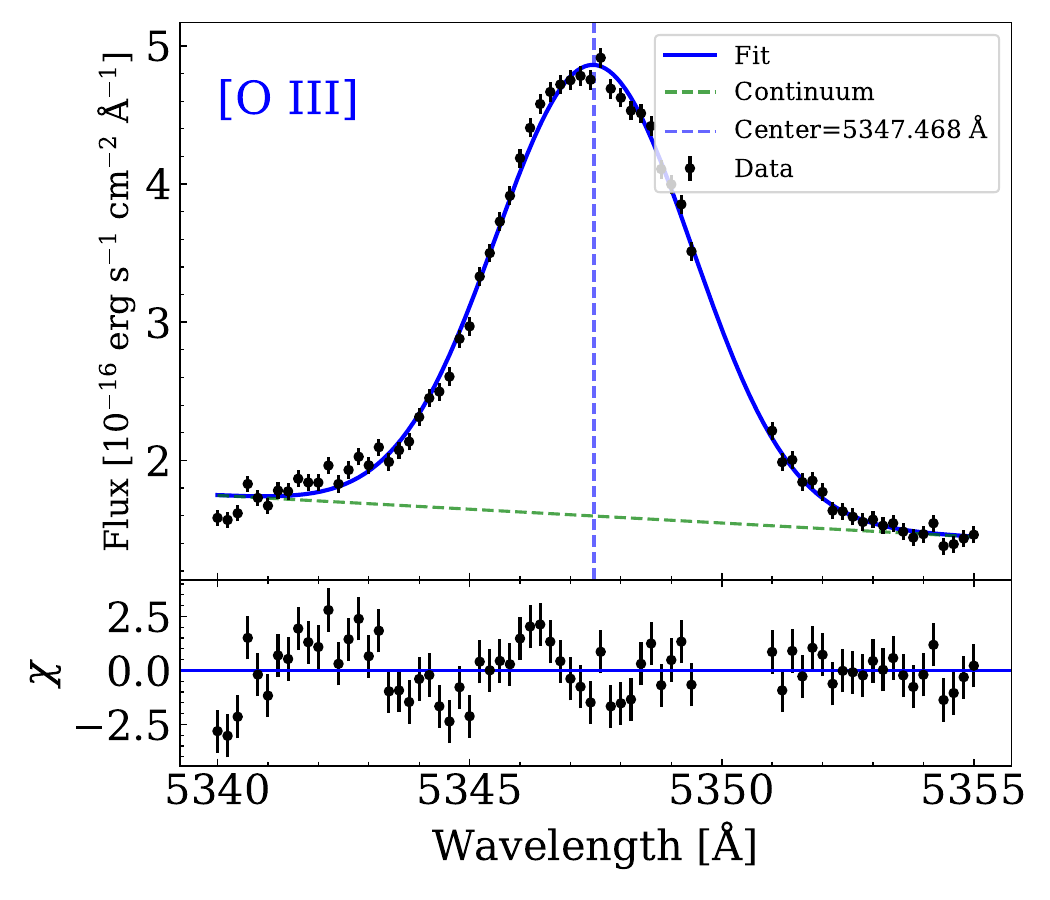}\\
    \includegraphics[width=0.31\linewidth]{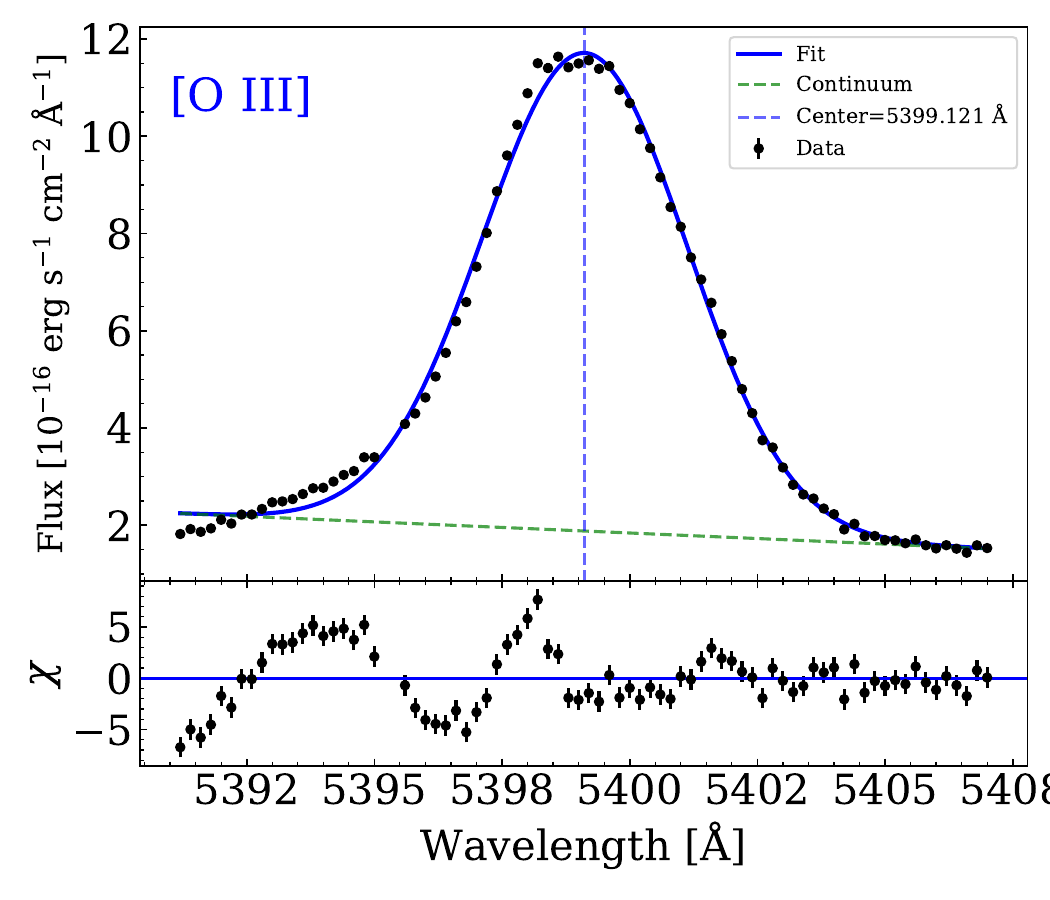}
    \includegraphics[width=0.31\linewidth]{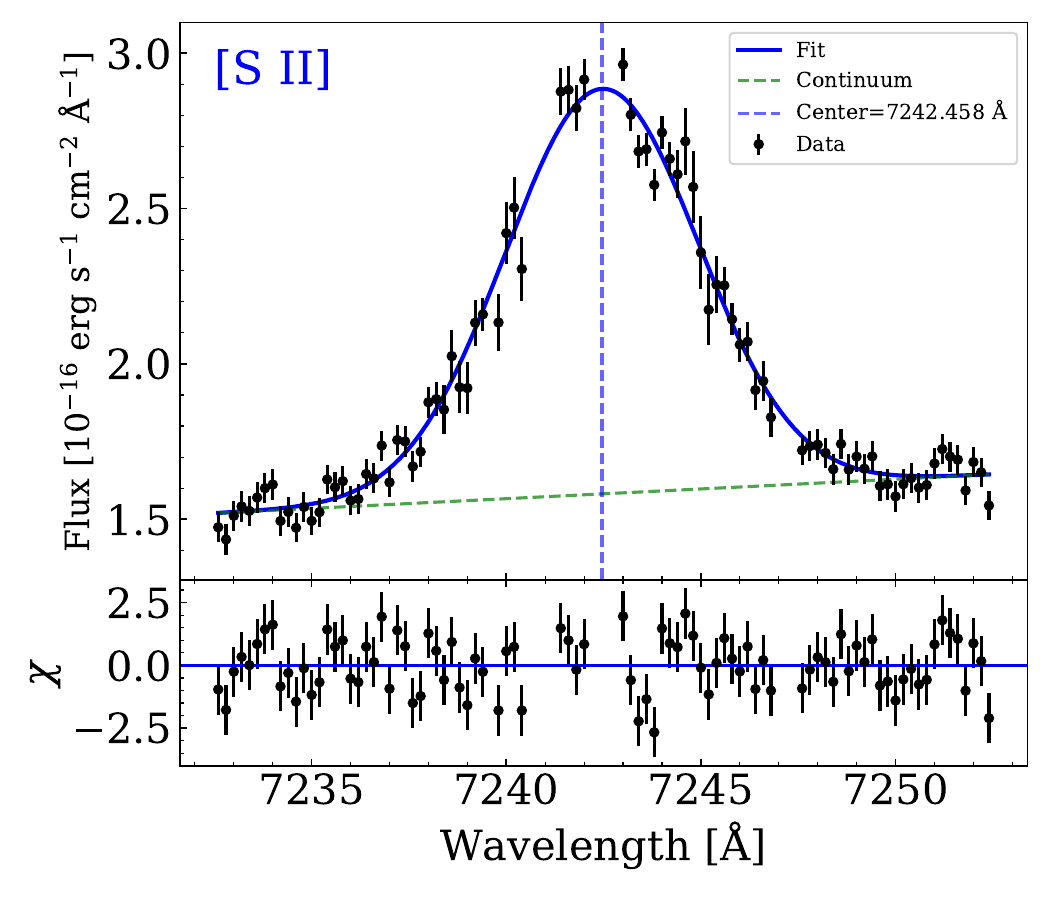}~~
    \includegraphics[width=0.31\linewidth]{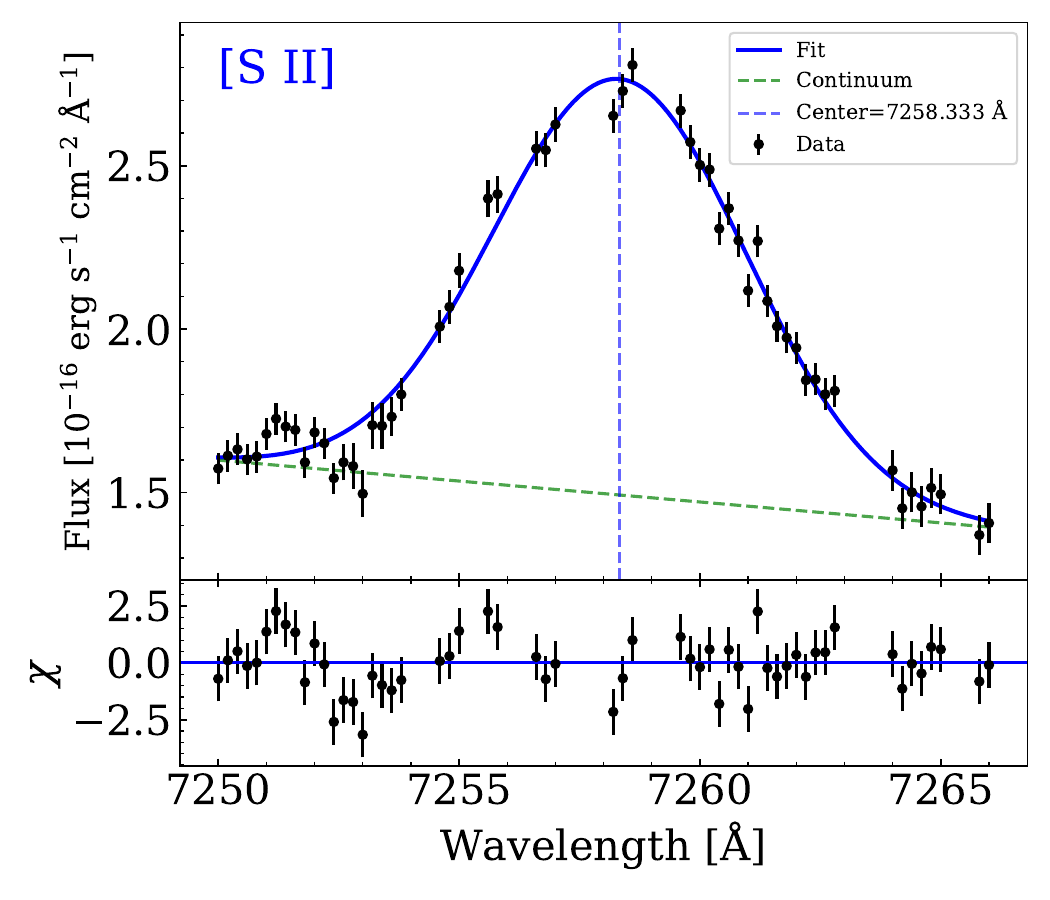}\\[-0.3em]
     \includegraphics[width=0.31\linewidth]{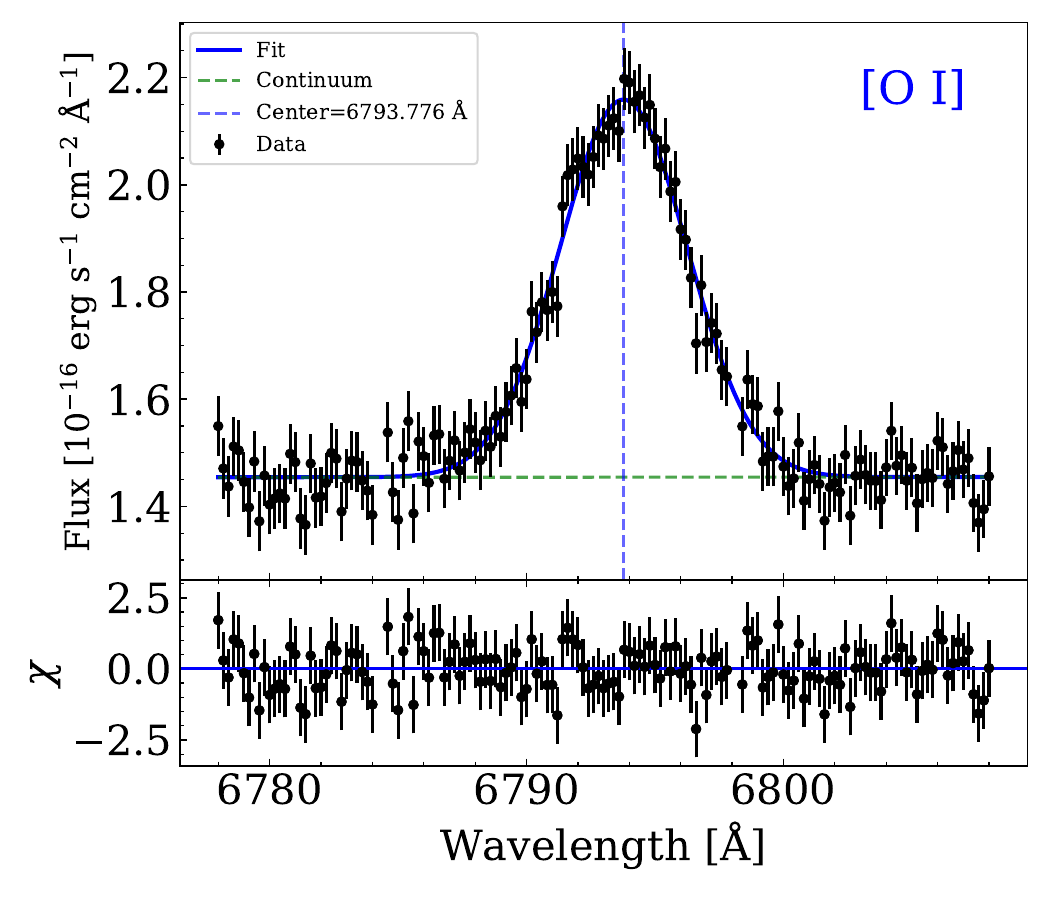}\\
   \includegraphics[width=0.97\linewidth]{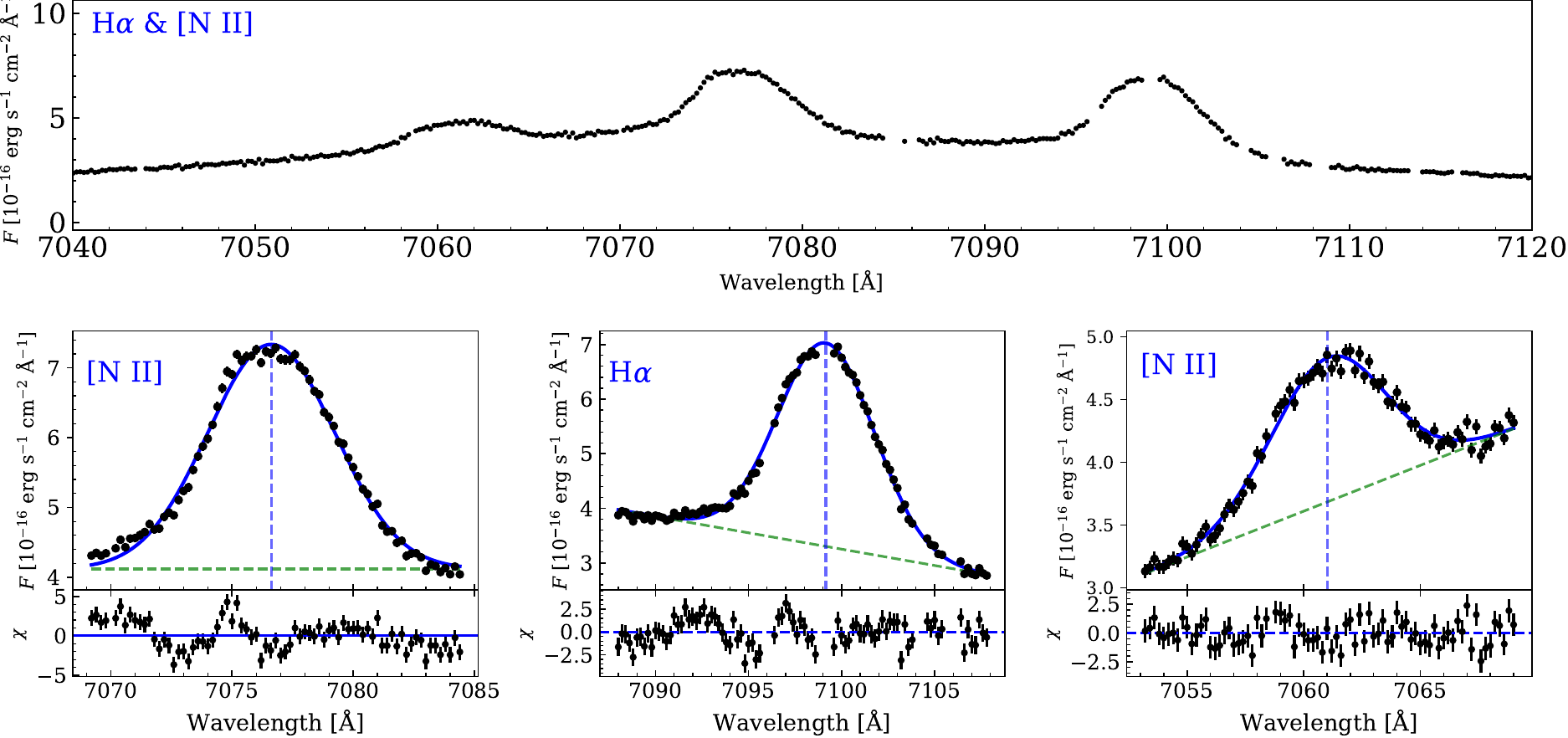}
    \caption{Fitting of a Gaussian and a linear continuum model to the emission lines observed by VLT/X-Shooter. Data are shown as black points. The Gaussian model is shown in blue, with the central wavelength indicated by a blue dashed line. The continuum is indicated by a green dashed line. The emission line is indicated with a blue label. The H$\alpha$/$[\ion{N}{ii}]$ lines are grouped together in the bottom four panels, where the top of the four shows the entire line complex, and the three lower panels indicate fits to the individual three lines, which can be well separated.}
    \label{fig:vlt-lines}
\end{figure*}

The presence of multiple emission lines allow us to identify the spectroscopic redshift of the source. Data are presented in Table~\ref{tab:redshift} and the corresponding models are shown in Fig.~\ref{fig:vlt-lines}. For each emission line, a Gaussian with a linear slope was fit to the data, providing us with the central observed wavelength and a statistical uncertainty. We calculate each line's redshift, each of which show consistency but indicate an uncertainty higher than the statistical values.
We average the redshift values and obtain $z=0.0784345\pm0.0000023$. This corresponds to a luminosity distance of 355.77\,Mpc.

\begin{table}
\centering
    \begin{tabular}{l|ccccl}
         Line & $\lambda_\mathrm{obs}$ & $\delta\lambda_\mathrm{obs}$ & $\lambda_\mathrm{rest}$  & z  & $\delta$z\\
         \hline
         $[\ion{O}{ii}]$ & 401.9642 & 0.0045 & 372.7 &  0.078493 & 0.000011\\
         H$\beta$ & 524.2072 & 0.0048 &  486.1 & 0.0783937 & 0.0000099 \\
        $[\ion{O}{iii}]$ & 534.7468 & 0.0018 & 495.9 & 0.0792064 & 0.0000037 \\
         $[\ion{O}{iii}]$ & 539.9121 & 0.00063  & 500.8 &  0.0780992 & 0.0000013\\
         $[\ion{O}{i}]$ & 679.7938 & 0.0065 & 630.0 & 0.078377 & 0.000010 \\
         $[\ion{N}{ii}]$ & 706.1033 & 0.0049 & 654.8 & 0.0783495 & 0.0000075\\
         H$\alpha$ & 707.6618 & 0.0016 & 656.3 & 0.078260 &  0.0000024 \\
         $[\ion{N}{ii}]$ & 709.9154 & 0.0015 & 658.3 &   0.0784072 & 0.0000023\\
         $[\ion{S}{ii}]$ & 724.2458 & 0.0049 & 671.6 & 0.0783887 &  0.0000073\\
         $[\ion{S}{ii}]$ & 725.8333 & 0.0050 &  673.1 & 0.0783331 & 0.0000075 \\
         \hline
         & & & &  \textbf{0.0784345} & 0.0000023 \\
    \end{tabular}
    \caption{VLT/X-Shooter detected emission line properties, including the observed wavelength and uncertainty and the rest frame wavelength. The last two columns present the calculated redshift and uncertainty.}
    \label{tab:redshift}
\end{table}

\subsection{\wisea and possible source confusion}
\label{subsec:source-conf}

\begin{figure*}
    \centering
    \includegraphics[width=\linewidth]{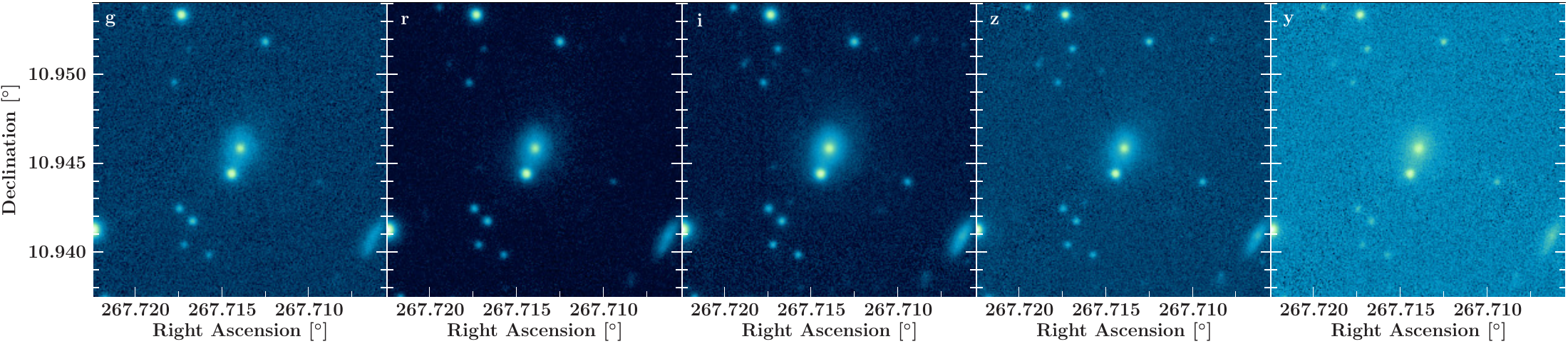}
    \caption{Pan-STARRS g, r, i, z, and y-band image showing a 60$\times$60\,arcsec (240x240 pixel) view centred on \wisea \citep{panstarrs-data}.
    }
    \label{fig:all-Pan-STARRS}
\end{figure*}

Given the relatively low redshift of the source, we investigate archival optical observations. 
We identify that Pan-STARRS shows an extended source at the \wisea coordinates with a secondary point source at a $\sim 5$\,arcsec  separation to the south-east \citep[see Fig.~\ref{fig:all-Pan-STARRS}; data provided by][]{panstarrs-data}.
The three UV filter images taken by \Swift/UVOT (see Fig.~\ref{fig:uvot-followup23}) only shows one, possibly slightly extended, source at the X-ray coordinates, matching the association of the X-ray and UV data with the extended source seen by Pan-STARRS.
\begin{figure}
    \centering
    \includegraphics[width=\linewidth]{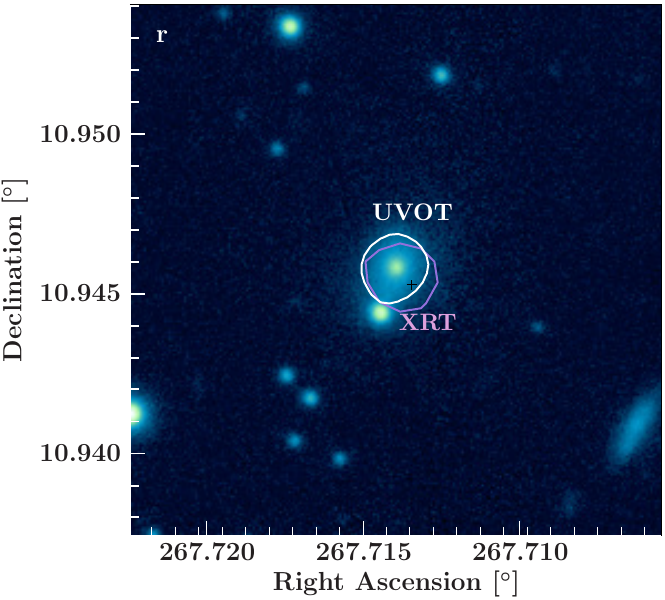}
    \caption{Pan-STARRS r-band image overlaid with the $3\sigma$ \Swift/XRT  and UVOT contours (purple and white, respectively). The black cross indicates the XRT centroid position.
    }
    \label{fig:src_conf_Pan-STARRS}
\end{figure}
The Pan-STARRS r-band image \citep[see Fig.~\ref{fig:src_conf_Pan-STARRS}; provided by][]{panstarrs,panstarrs-data} shows an additional source to the South-East of the \wisea coordinates. The "+" symbol shows the \Swift/XRT centroid position, while the light purple and white rings show XRT centroid uncertainty and \Swift/UVOT contour detections, respectively. 
XRT astrometry has systematic errors of $\sim 3.5$\,arcsec\footnote{\url{https://www.swift.ac.uk/user_objects/pos_docs.php.}}, consistent with our centroid uncertainty of $\sim4$\,arcsec, showing a good agreement between XRT/UVOT detections and the North-West extended source in Pan-STARRS. 

We further identify the South-Eastern source as a foreground star, ruling it out as a neutrino counterpart candidate. It is located to the south-east of the XRT location at an angular distance of $\sim 5$\,arcsec. This additional source is not detected in the UVOT image (see Fig.~\ref{fig:uvot-followup23}).
It is listed in the Gaia catalogue as Gaia DR3 4489754546891382912 \citep{gaia}. \citet{starhorse} derive the following stellar properties: an effective temperature of 5753.42\,K, a distance of 5.39\,kpc, and a stellar mass of 0.858\,$M_{\sun}$. Results by \citet{gaiaedr3dist} indicate a geometric distance of 3.22\,kpc. The updated catalogue by \citet{starhorse2} provides similar parameters as the first version: an effective temperature of 5255.24\,K, a distance of 4.936\,kpc, and a stellar mass of 0.825\,$M_{\sun}$.
In GSC 2.2 both sources are listed \citep{gsc2}, \wisea is listed as 
N100320116939 and classified as class 3 (Non-star), while the neighbouring source N100320116938 is classified as class 0 (star).
The combined information is sufficient to confidently classify the south-eastern source as a foreground star, irrelevant for consideration as a neutrino source or counterpart to the X-ray emission.

After identifying the extended source, \wisea, as a Seyfert 2 galaxy, and as the counterpart to the X-ray and UV emission as seen by \Swift, and \nus, we aim at identifying the properties of its extended emission, its host galaxy.

\subsection{Host galaxy of \wiseafull}
\label{subsec:host}
\wisea is listed as extended in multiple optical catalogues with no published galaxy type or morphology information.
It is also listed in the Candidate Galaxies behind the Milky Way Catalogue \citep{cgmw5} as CGMW\,5-44, which lists a galaxy with an extension of $\sim$0.2/0.1\,mm, where 1\,mm corresponds to $\approx$67 arcsec. This would suggest a size of 13.4/6.7 arcsec. At a luminosity distance of 355.77\,Mpc, this would correspond to projected sizes of 23.11/11.5\,kpc, 
The source is also listed in HyperLeda\footnote{\url{http://leda.univ-lyon1.fr/}} \citep{leda1,leda3} as LEDA 2807245 with an apparent diameter $\log_{10}\left(\frac{d_{25}}{0.1\,\mathrm{arcmin}}\right)=0.37\pm0.46$ and an axis ratio of
$\log_{10} \left(\dfrac{D}{d} \right)=0.24\pm0.10$ a major axis position angle of $105^\circ$ and a $56\fdg2$ inclination angle between the line-of-sight and the polar axis of the galaxy.
The apparent diameter in HyperLEDA corresponds to $d_{25}=0.234\pm0.67\,$arcmin, corresponding to $\sim$24.2\,kpc matching the size measurement by CGMW.
At an assumed inclination angle of $56\fdg2$ \citep{leda1,leda3}, this corresponds to a de-projected diameter as measured by HyperLEDA of $\sim$29.1\,kpc, though the uncertainty on the diameter is large.

\begin{figure*}
    \centering
    \includegraphics[width=\linewidth]{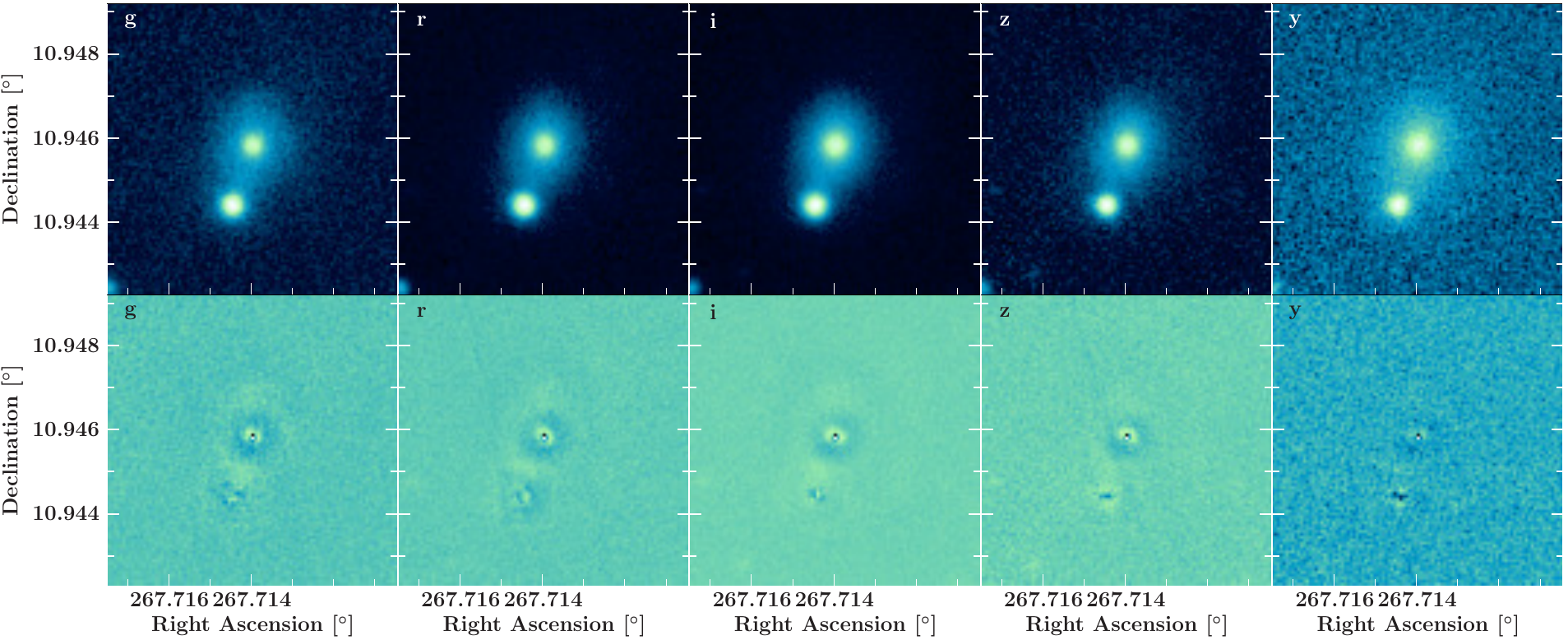}
    \caption{Galfit results using Pan-STARRS g, r, i, z, and y-band image showing a 25$\times$25\,arcsec (100x100 pixel) view centred on \wisea. The foreground star, as well as an additional star in the south-east corner are modelled with a PSF component in Galfit.\\
    Top row: Images used for Galfit fitting.
    Second row: Residual image from a single S\'ersic fit to the galaxy.
    }
    \label{fig:galfit-res}
\end{figure*}
The clearest image of the galaxy is given by the Pan-STARRS images (see Fig.~\ref{fig:all-Pan-STARRS}). In order to identify the galaxy morphology and its type, we use \texttt{GALFIT} \citep{galfit,galfit2} to model the galaxy profile.
As a first step, in order to generate a point spread function, we use a larger image size of 500 arcsec for all filters compared to the 60 arcsec image cutout (Fig.~\ref{fig:all-Pan-STARRS}). For the images in the filters g, r, i, z, and y, we utilize 762, 448, 657, 738, and 796 sources, respectively, to build an average PSF for each.

\begin{table*}
    \centering
    \begin{tabular}{l|llll|l}
         & $n$ &  $\theta$ & $r_e$  &  $q$ & $\chi^2_{\mathrm{red}}$\\
         \hline
        g  & $2.55\pm0.03$ & $-17.68\pm 1.08$ & $18.09\pm 0.45$ & $0.837\pm0.005$ &  1.3\\
        r & $1.97\pm 0.01$ & $-17.34\pm0.74$ & $14.12\pm0.15$ & $0.833\pm0.003$ & 1.2\\
        i & $1.92\pm0.01$ & $-19.69\pm0.62$ & $13.53\pm0.11$ & $0.837\pm0.002$ & 1.3\\
        z & $2.08\pm0.02$ & $-20.51\pm0.85$ & $13.32\pm0.17$ & $0.824\pm0.004$ & 1.2\\
        y & $2.09\pm0.03$ & $-21.42\pm1.2$ & $15.16\pm0.34$ & $0.809\pm0.006$ &  0.9\\
        \hline
    \end{tabular}
    \caption{one S\'ersic and both stars PSF models on 100/100px image.}
    \label{tab:galfit-one-sersic}
\end{table*}

Then we use \texttt{galfit} \citep[v. 3.0.5; ][]{galfit,galfit2} to obtain a fit to the galaxy using the individual PSFs. We fit a single S\'ersic profile and keep the sky background free to vary. The foreground star, as well as a star in the south-east corner are modelled with a PSF component. We obtain the following parameters: the S\'ersic index $n$, the axis ratio $b/a$ denoted as $q$, the half-light radius in pixels $r_e$ and the position angle $\theta$ calculated counter-clockwise from a vertical axis (where top is 0$^\circ$).
The results are presented in Table~\ref{tab:galfit-one-sersic}, and the input and residual images are shown in Fig.~\ref{fig:galfit-res}.
We note that the models describe the galaxy emission well. Residual artefacts indicate additional substructure that is not modelled by a disk alone, potentially indicating a strong bulge contribution. The SNR is not sufficient to model a more complex morphology. The axis ratio remains quite consistent across all filters at $q\approx 0.83$. 
The position angle and half-light radius show some mild variance in the different filters with 
$\theta \approx (-15)$ -- $(-20)^\circ$ and 
$r_e\approx 13$ -- $18$\,pixels, 
which corresponds to 3.25--4.5 arcsec and 5.6 -- 7.7\,kpc (projected size), which is a realistic effective radius \citep[see e.g., ][]{Quillety2023}. The S\'ersic indices are mostly consistent at values $n\approx 2.0$, with a higher measured value in the g-band. 
We calculate $r_{e,z}/r_{e,g}=0.73$, and $n_z/n_g=0.81$ and compare this to Fig.~2 in \citet{megamorph}; this and the S\'ersic fit suggest a most likely classification of the host galaxy morphology as an early-type disk galaxy (Sa-b), though a S0 or late-type spiral classification cannot be ruled out. It is, however, unlikely to be an elliptical galaxy.
A two component S\'ersic fit did not show any  drastic improvements in residual images. Due to the large number of free parameters, as well as the contamination from the foreground star, the two component model shows too many degeneracies and does not converge sufficiently.

\subsubsection{Radio-band detections}
\label{subsec:vla-results}
\begin{figure*}
    \centering
\includegraphics[width=0.9\linewidth]{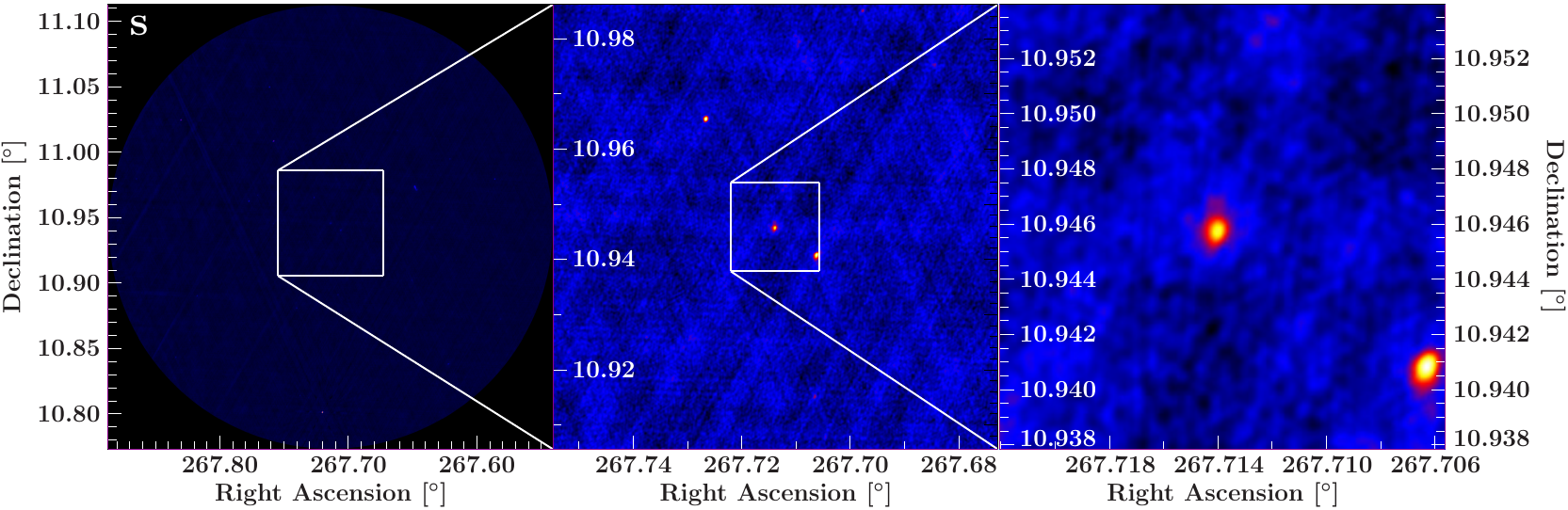}
    \includegraphics[width=0.9\linewidth]{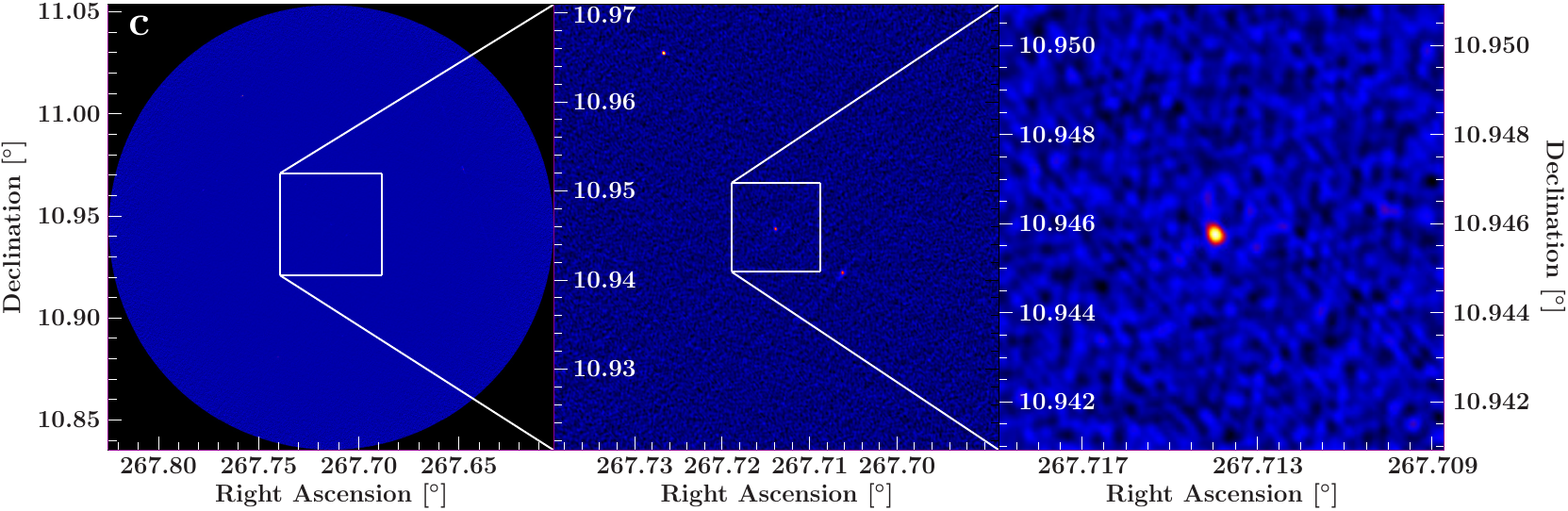}
    \includegraphics[width=0.9\linewidth]{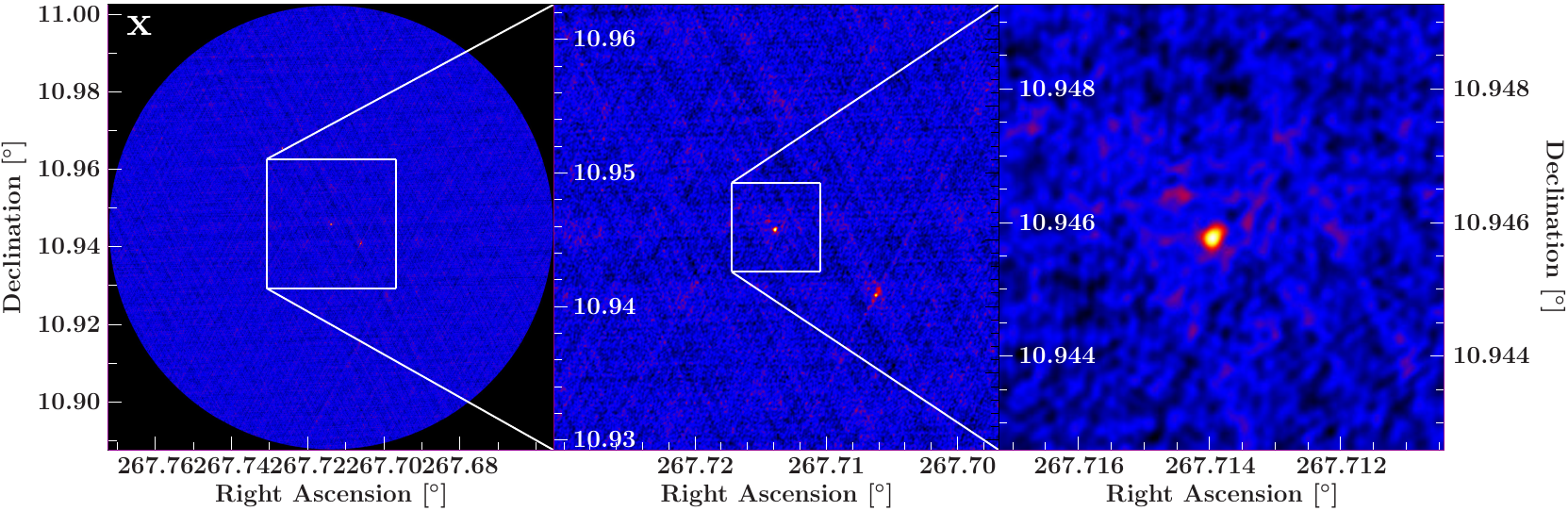}  
\includegraphics[width=0.9\linewidth]{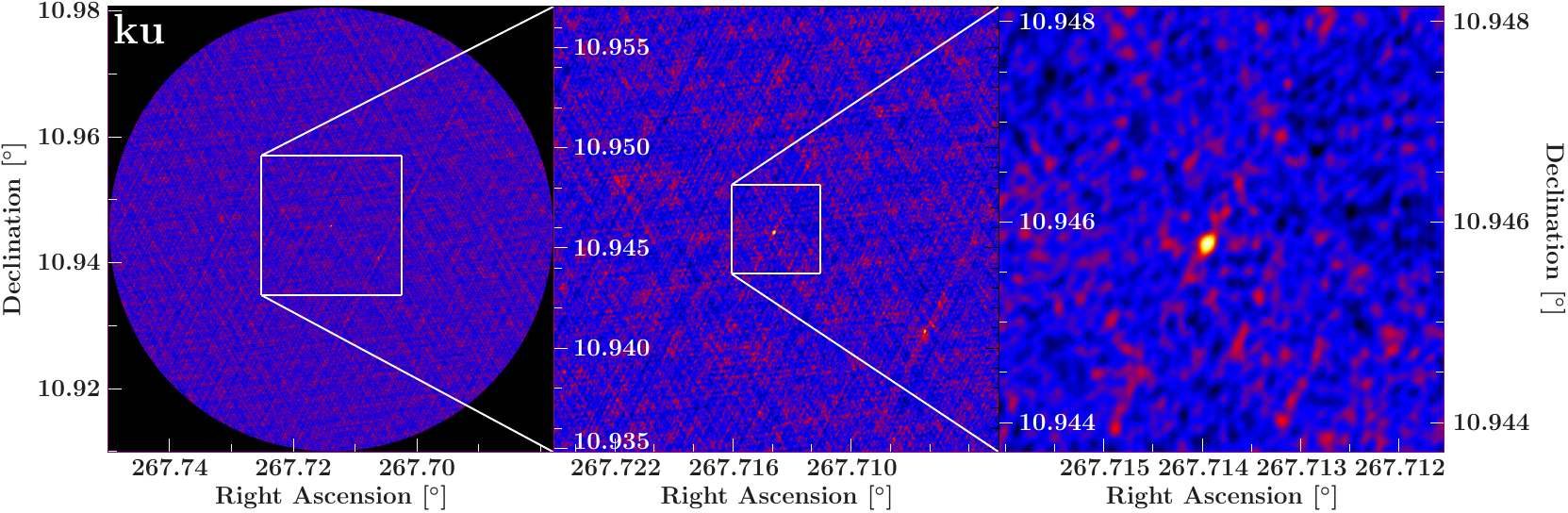}  
    \caption{
    From top to bottom: S, C, X, and Ku-band detections of \wisea. The left panel shows the entire observation.
    For all bands, the central panel is a 1000$\times$ 1000 pixel image, while the right image shows a 200 $\times$ 200 pixel view. The images are centred on the source coordinates.}
    \label{fig:vla-all-img}
\end{figure*}

Due to the X-ray detection in conjunction with the neutrino event, we performed additional observations with the Karl G. Jansky Very Large Array (VLA; see Sect.~\ref{subsec:vla-analysis}) to analyse any potential radio loudness/jettedness of the source due to previous connections of potentially jetted Seyfert galaxies with neutrino events \citep{ngc1068,IC200615A}.
We detected \wisea in all four VLA bands: S (3\,GHz), C (5.5\,GHz), X (9\,GHz), and Ku (14.5\,GHz) at flux densities of $198\pm 12$, $110\pm5$, $94\pm6$, and $80\pm7$\,$\mu$Jy, respectively.
The images from all four radio bands are presented in Fig.~\ref{fig:vla-all-img}. 

\begin{figure}
    \centering
    \includegraphics[width=\linewidth]{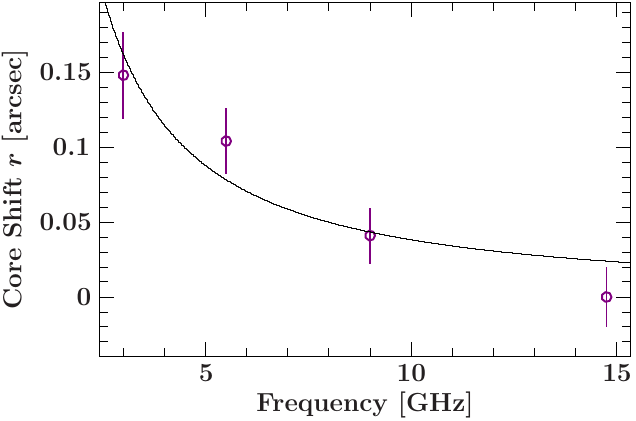}
    \caption{VLA core position offset $r$ as a function of the radio-band frequency. We apply a typical uncertainty to the Ku-band for modelling purposes.}
    \label{fig:core-shift-fit}
\end{figure}

The radio detection does not contradict the classification of \wisea as a Seyfert type 2 galaxy from optical spectroscopy (see Sect.~\ref{subsec:vlt-results}), as the measured fluxes are low enough that they do not imply an unusual radio loudness for such a galaxy. 
We calculate the radio loudness $R$, using the C-band flux at 5.5\, GHz, and the Pan-STARRS flux in the g-band. Averaged over 9 observations, the Pan-STARRS flux is measured at $F_{\nu,\mathrm{g}} = (1.412 \pm 0.006) \times 10^{-4}$\,Jy, using the \textit{psfFlux} as a proxy for the core flux of the AGN \citep{panstarrs,panstarrs-data}.
The radio loudness $R=F_{\nu,5\,\mathrm{GHz}}/{F_{\nu,4400\,\mathrm{\text{\AA}}}} \approx0.79$ is significantly below the typically given value of $R=10$ for identifying radio-loud sources, typical for a Seyfert-type AGN.
Unusually for a Seyfert galaxy, however, we measure a core-shift in VLA data.
\begin{table*} 
    \centering
    \begin{tabular}{cclllll}
         Band & $f$ & $\alpha$ & $\delta$ & $r$ & $\delta r$ & $R_\mathrm{projected}$\\
          & [GHz] & & & [arcsec] & [arcsec] & [pc]\\
         \hline
         Ku & 14.75 & $267.713930\pm0.0002083$ & $10.945785\pm0.00025$ & 0 & - & - \\
         X & 9 & $267.713921\pm0.000333$ & $10.945778\pm0.000375$ & 0.041 & 0.0187 & 70.7\\
         C & 5.5 & $267.713907\pm0.0004583$ & $10.945767\pm0.0005$ & 0.104 & 0.0218 & 179.4\\
         S & 3 & $267.713971\pm0.000833$ & $10.945777\pm0.0010833$ & 0.148 & 0.0290 & 255.3\\ 
    \end{tabular}
    \caption{VLA measured core positions and core shift $r$ in arcsec, as well as the uncertainty $
    \delta r$ (to Ku band)}
    \label{tab:vla-core-pos}
\end{table*}
The determined core coordinates, as well as the implied shift (relevant to the Ku-band) are listed in Table~\ref{tab:vla-core-pos}.
We model the core shift (see Fig.~\ref{fig:core-shift-fit}) with the function $r=a\cdot \nu^{-1/k_r}$. We obtain the best-fit values $a = 0.60 \pm 0.35$, and $k_r=0.84\pm0.28$.

The observed positional shift is likely caused by Synchrotron Self-Absorption (SSA), where photons become observable at the $\tau=1$ surface. The position of this surface depends on the absorption mechanism. For SSA, it is given by $r_c\propto \nu^{-1}$
\citep{Sokolovsky2011}. Specifically, this is caused by a relativistic flow of particles where the jet expansion lowers particle density and magnetic field strength, which affects the optical depth $\tau$.
The presence of a core shift, therefore, implies the existence of a weak, possibly small, but relativistic jet in \wisea. 
Under this assumption, we examine the VLA detections (Fig.~\ref{fig:vla-all-img}). In the S and C-bands, the rightmost panels show a potential low-significance extension towards the north.
The ``loop'' visible in the C-band extends a distance of 4.768 arcsec. At a luminosity distance of 355.77\,Mpc, this corresponds to a physical extent of at least 8.2\,kpc.
De-projected at an assumed inclination angle of $56\fdg2$ \citep{leda3}, this would correspond to a jet size of 14.7\,kpc. This suggests a weak jet, possibly extending beyond its host galaxy, but the radio extension is not definitive.
A few Seyferts have been known to exhibit radio jets, including the neutrino source NGC 1068 \citep{Wilson1980,Ulvestad1984,Ho2001,Mutie2024}.

\begin{table}
    \centering
    \begin{tabular}{l|ll}
         Bands & $\Delta r_{\mathrm{mas}}$ & $\Omega_{\mathrm{r\nu}}$ [pc/GHz]\\
         \hline
         Ku - X &   41 & 1.404$\times 10^3$\\
         X - C & 53 & $1.32\times 10^3$\\
         C - S & 229 & $2.24\times 10^{3}$
    \end{tabular}
    \caption{Core shift calculations results}
    \label{tab:core-shift-results}
\end{table}

The core shift sizes measured for \wisea are unusually large, AGN core shifts in blazars are usually at scales of a few milliarcseconds or below \citep[see e.g.,]{Pushkarev2012}.
We obtain the measure for the core position offset $\Omega_{r\nu}$ following \citet{Lobanov1998}. The results are presented in Table~\ref{tab:core-shift-results}, which show good consistency across the bands indicating reliable positional data.
From a fit to the VLA data, we obtain the spectral index $\alpha=-0.58\pm0.17$. Assuming equipartition we use equation~5 from \citet{OSullivan2009}, related to previous work by \citet{Lobanov1998, Hirotani2005}, to calculate $B_1$, the magnetic field at a distance of 1\,pc. 
The least well known quantities are the jet half opening angle $\phi$, and the viewing angle $\theta$, as well as the Doppler factor $\delta$. We also do not have kinematic information, such as the apparent jet speed $\beta_\mathrm{app}=v_\mathrm{app}/c$. Typical values of jet half opening angle measured for blazars are in the range of 1--5$^\circ$ \citep{Pushkarev2009,OSullivan2009,Pushkarev2017}. We assume a conservative jet opening angle of 5--10$^\circ$. We test a variety of Doppler factors ranging from 1--8. With an inclination angle of 33\fdg8 (derived under and assumption of a 90$^\circ$ angle between the galactic plane and the outflow), we obtain values for the magnetic field strength at 1\,pc of $B_1=$9--14\,G. These are unreasonably high magnetic field strengths, suggesting that equipartition is not a valid assumption and/or casting doubt on the validity of the core shift detected as a result of a relativistic outflow.
Due to a lack of information at VLBI resolution, this cannot be further tested.

\subsection{Black hole mass estimation}
\label{subsec:bh-mass}
A problem with the determination of the black hole mass in type 2 AGN is the lack of broad emission lines. Even in sources with broad emission lines a discrepancy occurs between $M_{\bullet}-\sigma$ and polarimetric broad emission lines \citep{Zhang2008}. To reliably measure the black hole mass in type 2 AGN, we need to utilize the $M_{\bullet}-\sigma_{\ast}$ relationship \citep{Ferrarese2000, Kauffmann2003, Bian2007}. 
In some type 2 AGN, the presence of water masers allows for a determination of black hole mass \citep[e.g.,][]{Miyoshi1995,Ishihara2001,Yamauchi2012}.

\begin{figure*}
    \centering
    \includegraphics[width=0.48\linewidth]{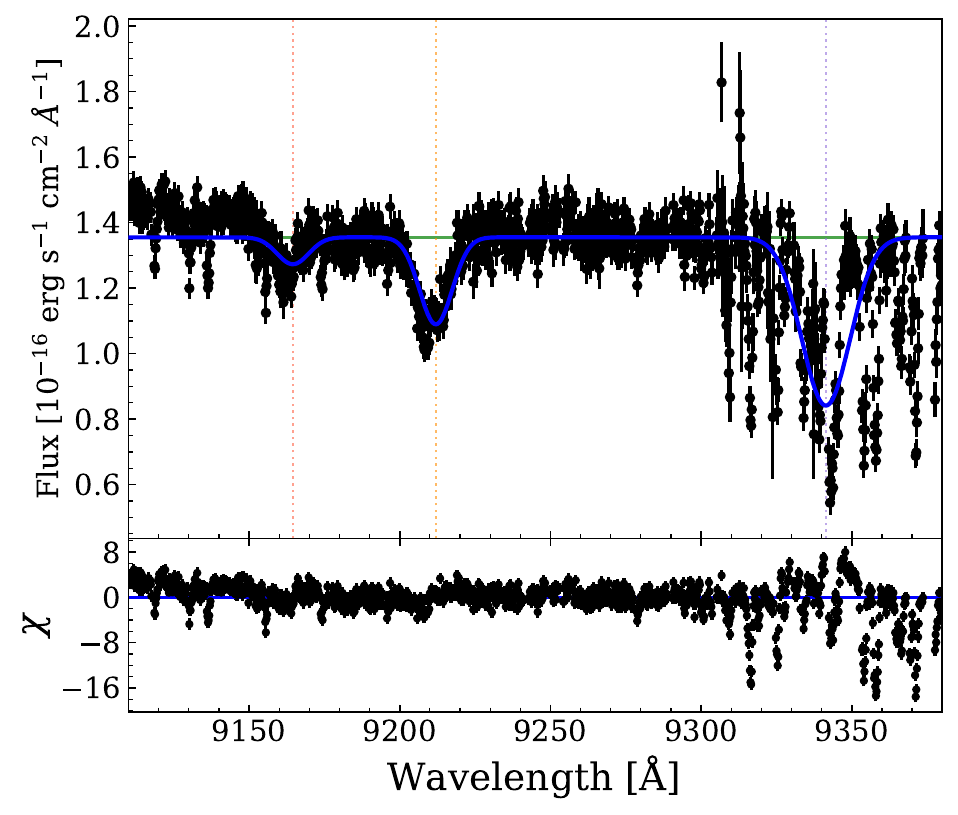}
    \includegraphics[width=0.48\linewidth]{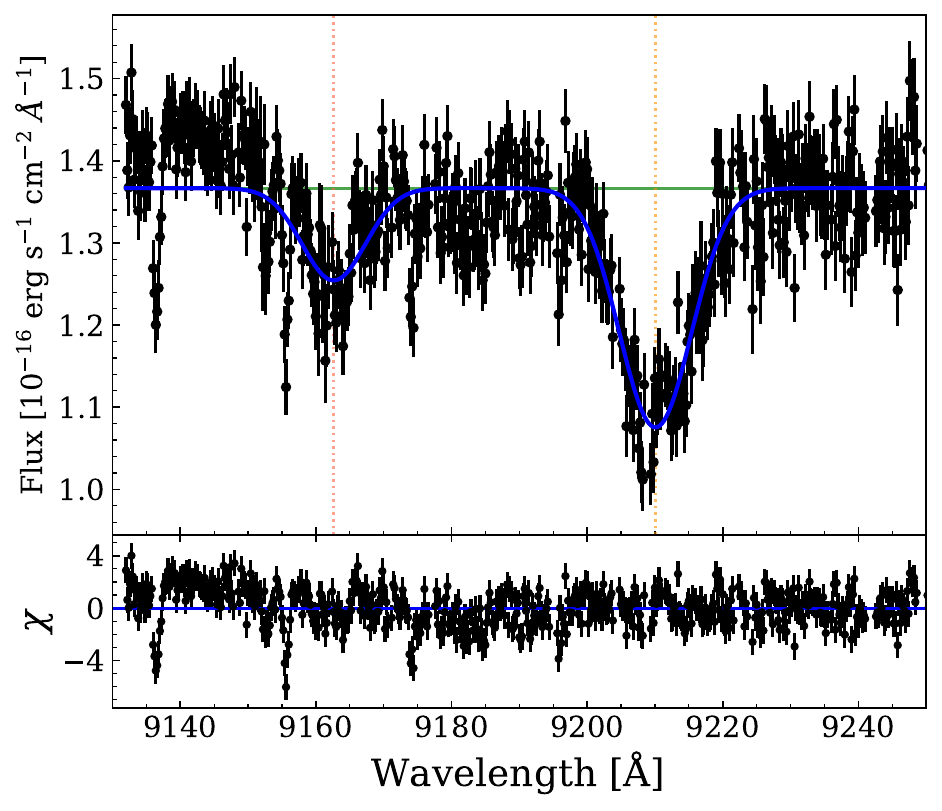}
    \caption{VLT data showing the $[\ion{Ca}{ii}]$ absorption triplet. \textsl{Left:} The full triplet has been modelled with a reduced $\chi^2=9.68$ due to the telluric components in the highest wavelength line. \textsl{Right:} Only the two lower wavelength lines are modelled, with $\chi^2=2.03$}.
    \label{fig:caii}
\end{figure*}

In our VLT data (see Sect.~\ref{subsec:vlt-results}), the Mg triplet at $\lambda_\mathrm{rest}=5175$\,\AA\ is not detected. Two of the $[\ion{Ca}{ii}]$ triplet absorption lines are detected, while the third is affected by telluric absorption (see Fig.~\ref{fig:caii}).
We determine $\sigma_{\ast}=167.98\pm16.27$\,km/s.
Using the M-$\sigma_{\ast}$ relation \citep{Ferrarese2000,Gebhardt2000}, we obtain consistent estimates for the black hole mass using \begin{equation}
\log_{10}\left( \dfrac{M_{\mathrm{BH}}}{M_{\sun}}\right) = a + b\cdot\log_{10} \left(\dfrac{\sigma_\mathrm{ast}}{200\,\mathrm{km/s}}\right)\quad.
\end{equation}
Using values for a and b (typically denoted $\alpha$ and $\beta$, which we avoid here to reduce confusion with the SED model parameters) from \citet{Tremaine2002,Gueltekin2009,McConnell2013}, we obtain black hole mass estimates in the range $\log_{10}M_{\bullet}/M_{\sun}\approx 7.79-7.89$. 
We note that Seyfert galaxies show scatter in their $M_{\bullet}-\sigma$ relationship, possibly due to rotational broadening \citep{Woo2015}, so this should be treated as an estimate of its black hole mass.

\subsection{Multiwavelength SED}
\label{subsec:sed-res}
\begin{figure*}
    \centering
    \includegraphics[width=\linewidth]{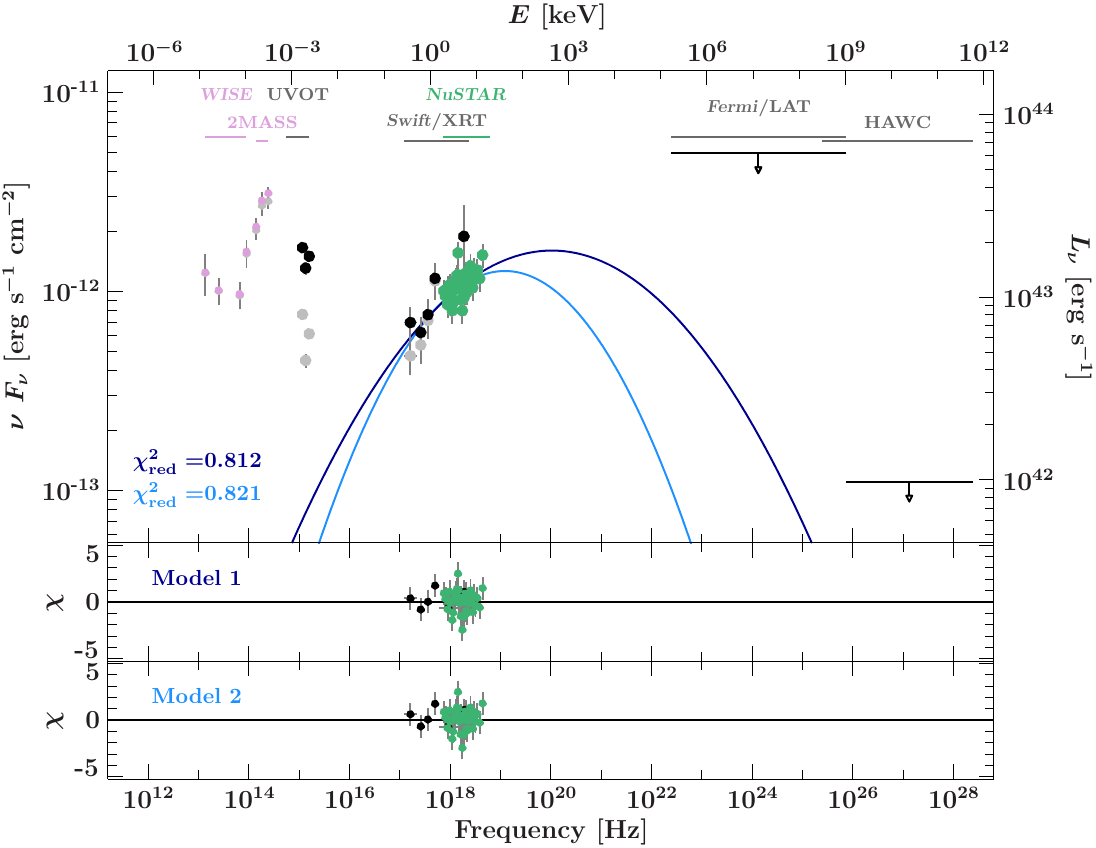}
    \caption{Multiwavelength SED of \wisea; data taken contemporaneously with the neutrino event are shown in black/green, while archival data is shown in pink. The deabsorbed data (see Sect.~\ref{subsec:deabs}) is shown in colour, while observed data are shown in gray. Two different models are shown in dark blue and light blue, with corresponding residuals shown in the bottom two panels.}
    \label{fig:sed}
\end{figure*}

In this section, we present a multiwavelength SED of \wisea, which we utilize to estimate the expected number of IceCube neutrino detections from the source. For details on the methods see Sects.~\ref{subsec:methods-mwl} -- ~\ref{subsec:deabs}. The SED is shown in Fig.~\ref{fig:sed}, where data taken during the follow-up of the neutrino event are displayed in black/green, observed data are shown in gray, and archival data are displayed in pink. The data have been corrected for extinction and absorption.  \nus data are shown in green to distinguish them from the \Swift/XRT data points.
As is typical for a Seyfert-type AGN, there is no detected $\gamma$-ray flux. The upper limits have been taken from values published during the neutrino follow-up \citep{gcn_fermi,gcn_hawc}. We model the high-energy flux with an empirical parabolic model. While low-energy photons in the radio--UV band are likely to originate from synchrotron processes (as well as contributions from the host galaxy), the high-energy emission has the potential to consist of a combination of leptonic and hadronic photons.
Due to the lack of data above 100 keV, we choose two possible models that describe the data comparably well.
These models have their $\beta$ component frozen to values of 0.055 (model 1, dark blue) and 0.1 (model 2, light blue). 
 We only leave two free parameters, the normalization, and the slope $\alpha$. The pivot energy for both models is frozen at 1\,keV. The equivalent neutral hydrogen column has been frozen to the Galactic value of $1.03\times10^{21}$\,cm$^{-2}$.
Fit results and parameters are presented in Table~\ref{tab:sed-params}.
\begin{table}
    \centering
    \begin{tabular}{c|lll|ll|l}
         M & Norm & $\alpha$ & $\beta$ & $\chi^2$ & $\chi^2_\mathrm{red}$ & $F_{0.1-3\times10^8\,\mathrm{keV}}$\\
         & [$10^{-4}$]  & &  & & & [$10^{-11}$] \\
          & & &  & & & erg/s/cm$^2$\\
         \hline
          1 &  $4.1^{+0.7}_{-0.5}$ & $1.71^{+0.08}_{-0.06}$ & 0.055  & 35.73 & 0.812 & $1.74\pm0.07$\\
          
          2 & $4.0^{+0.6}_{-0.5}$ & $1.66\pm0.07$ & 0.1  & 36.13 & 0.821 & $1.03\pm0.04$ \\
    \end{tabular}
    \caption{SED fit parameters and statistics for models presented in Fig.~\ref{fig:sed}. The first column indicates the model number as references in Fig.~\ref{fig:sed}.}
    \label{tab:sed-params}
\end{table}

\subsection{Neutrino number}
\label{sec-nunum}
In order to estimate the neutrino flux from this source, we first assume that the entire high-energy photon emission originates from hadronic processes and then apply a scaling factor in a second step, to account for non-hadronic contributions (see Sect.~\ref{subsec:scaling}).
We calculate the SED model fluxes for both models in the range of 0.1 -- $3\times10^8$\,keV, which is given in Table~\ref{tab:sed-params}. While the fluxes from both models are not drastically different, they provide a realistic range of fluxes that would be measured in this energy range. Due to the logarithmic scaling of the SED, it is generally only essential to cover the energy near the peak to ensure most of the flux is included. 
With the flux value, we apply the calculation of neutrino numbers, which are shown in Sect.~\ref{subsec:scaling} and have originally been taken from \citet{IC200615A}.
This calculation assumes a neutrino spectrum with a powerlaw index, we test two values, $\Gamma_\nu=1.9$, and $\Gamma_\nu=2.89$, where the latter value was taken from \citet{Abbasi2021}. A harder index was derived for other individual sources, such as NGC 7469 \citep{Yang2025}. We present the results in Table~\ref{tab:nu-num}.
\begin{table}
    \centering
    \begin{tabular}{l|lll}
         M & $\Gamma_\nu$ & $N$ & $N_\mathrm{scaled}$\\
         \hline
         1 & 1.9 & 0.2667 & 0.027\\
         2 & 1.9 & 0.1572 & 0.016\\
         \hline
         1 & 2.89 & 0.3090 & 0.031\\
         2 & 2.89 & 0.2195 & 0.022\\
    \end{tabular}
    \caption{Neutrino number $N$ and scaled neutrino number $N_\mathrm{scaled}$ for both Model 1 and Model2.}
    \label{tab:nu-num}
\end{table}
The resulting numbers are dependent on the neutrino spectrum and input model, with values ranging from $\approx 0.15-0.3$. 
This is the total number of predicted neutrinos detected by IceCube within 4110\,days (from the start of the experiment to the detection of the event), taking into account the IceCube effective area for muons. While an expected neutrino number below unity may appear pessimistic, it is in fact what we anticipate. Given the many Seyfert galaxies of comparable brightness to \wisea, an expected number of $\sim$1 for each would imply hundreds of detected neutrinos over this period, far more than are observed. 
Moreover, because the counts involved are inherently low, a Poisson description is appropriate. For expectation values of $0.15-0.30$, the probabilities of observing a single neutrino event are 13 and 23 per cent, respectively. These probabilities do not quantify the likelihood that the association is real. Rather, they give only the probability of detecting a neutrino under the assumption that the association is correct.
There are also many Seyferts with a brightness drastically exceeding \wisea, so it would not make sense to observe a faint source instead of the brightest known Seyferts. This is related to the scaling factor.
One of the assumptions is that the entire X-ray flux is hadronic in origin (see Sect.~\ref{subsec:scaling}). We apply a possible scaling factor to produce a more realistic number of neutrinos, which produces expected neutrino numbers $0.016$--$0.031$. This scaling factor is not well understood or studied for Seyfert galaxies due to the issues disentangling hadronic and leptonic components in the EM spectrum. Therefore, it is unclear if all Seyferts have a similar ``hadronicness'' or whether some specific sources have a higher fraction of hadronic emission. Generally, we expect all AGN to have low fractions of hadronic components, with dominant leptonic components. As this cannot currently be well constrained in the SED, the scaling factor requires a population level analysis, which is beyond the scope of this project.

Due to the difficulties of neutrino detection and follow-up, there are several possible scenarios:
\begin{enumerate}
    \item \wisea is the correct association, and has produced the observed neutrino event.
    \item Another known X-ray source (see Table~\ref{tab:2rxs}) has produced the observed neutrino event. In this case, their much lower X-ray flux would require further investigation.
    \item An unknown source, or a known source with low X-ray flux is responsible for \ic. This would require a process to suppress the high-energy photon flux that is expected to accompany the neutrino emission.
    \item \icfull\ was not an astrophysical neutrino event.
\end{enumerate}

We also note that the redshift of \wisea is higher than those of previously detected Seyfert counterparts, such as NGC 1068 \citep[$z\sim 0.00348$, $d_L=14.94$\,Mpc;][]{bass} and other possible neutrino sources such as NGC 4151 \citep[][$z\sim0.00315$, $d_L=13.52$]{Neronov2024,Abe2025,bass} and NGC 3079 \citep[$z\sim 0.0035$, $d_L=15.04$][]{Neronov2024}. NGC 7469 was detected coincident with two neutrino events at a redshift of $z=0.016$ \citep[$d_L=70\,$Mpc;][]{Sommani2025}, still significantly closer than \wisea.
As we expect a lower neutrino flux at larger distance, it explains why we do not detect a large number of neutrino events from the many distant Seyfert sources.

Due to a lack of reliable information about the distribution of Seyfert galaxies and their fluxes, we cannot provide an exact estimation of the chance coincidence. However, we analysed the distribution of sources in eROSITA.
eRASS1 lists 7,943 sources exceeding a flux of $1\times 10^{-12}$\,erg/s/cm$^2$ (in 20,626.5\,deg$^2$). This provides a rate of $\sim 0.39$ bright sources/deg$^2$. For the area covered by XRT, this corresponds to a Poisson probability of $\sim28$ per cent of detecting one source of similar brightness, suggesting a $\lesssim2\sigma$ association of \wisea with \ic. We note that due to a lack of firm associations, this sample includes all source types. While Seyfert galaxies make up a large fraction of the eROSITA data, this chance coincidence should be considered a vague estimate.
However, it is possible that \wisea is not associated with \ic, and this represents a chance coincidence. Only population-level analyses will provide a firm answer on the origin of neutrino events, as well as the mounting evidence of continued coincidences between AGN and neutrino events.

Based on these results, we cannot rule out that \wisea is an incorrect association with \ic, but is the only viable, detected counterpart assuming an astrophysical origin for the neutrino event.
While individual follow-up campaigns may not yield conclusive evidence, systematic monitoring is essential to reveal population-wide patterns and provide statistically robust constraints. \wisea\ is not the first jetted Seyfert galaxy associated with a potential neutrino counterpart; NGC\,1068 has been reliably linked to neutrino emission in a catalogue analysis \citep{ngc1068}. An excess of neutrino in coincidence with Seyfert galaxies has been identified in a stacking analysis \citep{IC2026}.
For NGC 1068, the detected X-ray flux is approximately an order of magnitude higher than for \wisea \citep{ngc1068}, consistent with a larger number of detected neutrino events.
Other notable precedents include IceCube-190331A---the first such association with a Seyfert galaxy---as well as IceCube-200615A, and the association of one source to two separate alerts, IceCube-220424A and IceCube-230416A \citep{ic190331a,IC200615A, Sommani2025}.
Table~\ref{tab:x-ray-lums-sey} compares the 2--10 keV X-ray luminosity of Seyferts that are possibly associated with neutrino events. We note that the highest luminosity was seen in the counterpart associated with IceCube-200615A \citep{IC200615A}, but that all of these possible counterparts show comparable luminosities of $10^{42}$--$10^{43}$\,erg\,s$^{-1}$.
\begin{table}
    \centering
    \begin{tabular}{l|p{3cm}|lc}
         Neutrino Event & Possible counterpart & $L_X$ & $d_L$ \\
         && [erg/s] &[Mpc]\\
         \hline
         IC-190331A & 1WGA J2229.4$-$2018 & $1.3^{+2.1}_{-0.9}\times10^{43}$ & 1376\\
         Catalogue & NGC 1068 & $7\times 10^{43}$ & 16.3\\
         Catalogue & NGC 4151  & $3-20 \times 10^{42}$ & 14.3\\
         Catalogue & NGC 3079 & $1-10\times 10^{42}$ & 15.8\\
         IC-200615A & 1RXS\,J093117.6+033146 & $2.08\times 10^{44}$ & 1007\\
         IC-220424A & NGC 7469 & $4.2\times 10^{43}$ & 70.5\\
         IC-230416A & NGC 7469 & $4.2\times 10^{43}$ & 70.5 \\
         IC-220303A & \wisea & $2.6\times10^{43}$ & 356\\
    \end{tabular}
    \caption{Comparison of 2--10\,keV X-ray luminosities of potential neutrino counterparts from \citep{ic190331a,Marinucci2016,IC200615A,Nandra1998}, as well as this work. Luminosity distances have been calculate from the source redshifts provided in the references.}
    \label{tab:x-ray-lums-sey}
\end{table}

\subsection{Neutrino spectrum}
\label{subsec:corona-spec}
\begin{figure}
    \centering
    \includegraphics[width=\linewidth]{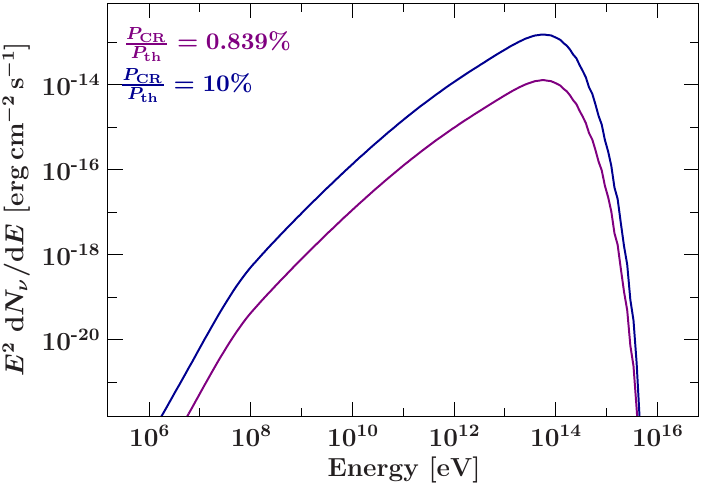}
    \caption{Model for coronal neutrino spectrum for \wisea from \citet{Murase2020}. Two different pressure fractions are represented.}
    \label{fig:murase-numodel}
\end{figure}
In addition to the empirical model in Sect.~\ref{sec-nunum}, in this section, we calculate the expected coronal neutrino spectrum.
We follow the model by \citet{Murase2020} to calculate the coronal neutrino spectrum~\citep[see also][]{Murase2026}\footnote{\url{https://github.com/pegasuskmurase/ModelTemplates/tree/main/AGNcoronaMM_MKM20model}}.
We use $\log_{10} L_X=43.38$ and $\log_{10}M_{\bullet} = 7.8$. The resulting figure~\ref{fig:murase-numodel}, shows two different pressure fractions representing a plausible range, where $P_\mathrm{CR}$ is the cosmic-ray pressure fraction and $P_\mathrm{th}$ is the thermal pressure of the hot coronal plasma. 
This pressure fraction parametrizes the nonthermal proton energy compared to thermal plasma energy.
We note that the coronal neutrino spectrum peaks at fluxes of $\sim 1.5 \times10^{-13}$\,erg/s/cm$^2$ for the higher CR fraction. This is a factor of $\sim 60-100$ lower than the maximum possible neutrino flux determined from empirical data (see Sect.~\ref{subsec:neutrino-spec}).
This is consistent with the assumption that the dominant flux component is leptonic and explains why the detection of astrophysical neutrinos is not a very frequent occurrence.

\subsection{Other known sources}
\label{subsec:other-sources}
While \wisea presents an interesting case of a jetted Seyfert galaxy with strong X-ray emission that makes it a likely counterpart to the neutrino event \ic, we consider other known sources that could have produced the neutrino in the following sections.

While \Swift/XRT only detected one bright source (\wisea), there are zero ROSAT sources within the 50 per cent uncertainty region and four sources within the 90 per cent region \citep{2RXS}. The area of the neutrino event is not covered by the Western half of the publicly available eROSITA data \citep{eRASS1}. Table~\ref{tab:2rxs} lists all 2RXS sources within the 90 per cent uncertainty region by distance from the neutrino event coordinates, including their ROSAT flux and catalogue associations. We discuss the four individual sources in detail. None of them were in the area covered by the \Swift/XRT tiling observations.

\begin{table*}
    \centering
    \begin{tabular}{clllc|cccc}
         \# & 2RXS & 1RXS & NED & Type & $\alpha_{\mathrm{J}2000}$ &  $\delta_{\mathrm{J}2000}$ & $\theta$ & $F_\mathrm{2RXS}$ \\
         & & &&& [$^\circ$] & [$^\circ$] & [$\arcmin$] & [$10^{-13}$\,erg\,s\,cm$^{-2}$]\\
         \hline
        1&J$175459.2+115559$ & -- & --  & ? & 268.747 & 	11.933111 & 63.596 & $4.45\pm2.24$\\
        2&$175239.5+102432$ & J$175239.2+102422$ & WISEA J$175239.09+102429.3$ &  star &268.16475 & 	10.409139 & 64.34& $20.67\pm4.18$\\
         3&J$174708.1+105525$ & J$174708.2+105525$ & WISEA J$174708.29+105523.7$ & ? &266.784 &10.923833 & 66.802 & $2.11 \pm 0.88$ \\
         4&J$174920.3+102127$ & -- & -- & ?  & 267.335 & 10.35775 & 69.369 & $2.75\pm1.37$  \\
    \end{tabular}
        \caption{ROSAT-detected sources that are consistent with the 90 per cent neutrino uncertainty region \citep{2RXS}. 
    The columns list their 2RXS names, 1RXS (if available), a NED name (if a source within 0.3\arcmin is found), the J2000.0 epoch right ascension ($\alpha$) and declination ($\delta$), and the distance from the best-fit neutrino position, as well as the 2RXS fluxes that are derived from an assumed power law model with a photon index of $\Gamma=1.7$.}
    \label{tab:2rxs}
\end{table*}

\subsubsection{2RXS J$175459.2+115559$}

This source is the closest ROSAT source to the neutrino coordinates, at a low ROSAT flux with a detection of only 21 photons in 138.02\,s of exposure ($8.43\sigma$).
Within $20$ arcsec, there is no known catalogue counterpart; within $30\arcsec$, there are 5 2MASS/WISE sources that are possible counterparts to this X-ray source: WISEA J$175457.77+115557.1$ (0.371 arcmin), WISEA J$175459.98+115538.6$ (0.384 arcmin), WISEA J$175459.94+115621.5$ (0.406 arcmin), 2MASS J$17550067+1155450$ (0.415 arcmin), and WISEA J$175458.26+115619.3$ (0.417 arcmin). Neither of these have a classification, redshift, or multiwavelength detection associated with them, making it difficult to identify the optical counterpart to the limited angular precision of ROSAT. 
We consider that 2RXS J$175459.2+115559$ could be a Seyfert galaxy due to its X-ray and IR detection. Due to its low X-ray flux, we do not consider it a statistically valid counterpart for \ic\ \citep{IC200615A}.

\subsubsection{2RXS J$175239.5+102432$}
This source is likely associated with WISEA J$175239.09+102429.3$ \citep{wise}, due to its angular separation of 0.124\,arcmin. The median angular separation between a 2RXS source and its counterpart is 0.25\,arcmin \citep{2RXS}. 
Its coordinates are also consistent with Gaia DR3 4488925446407208960 (7.56\,arcsec), which is perfectly consistent with WISEA J$175239.09+102429.3$ (0.65\,arcsec), which is classified as a star. Given the reliable Gaia position, we consider this to most likely be an X-ray emitting star.

\subsubsection{2RXS J$174708.1+105525$}
2RXS J$174708.1+105525$ has a matching 1RXS source. Within 0.25 arcmin, only one IR counterpart matches, WISEA J$174708.29+105523.7$ (0.048 arcmin). It is not listed as matching with another source. It has no classification, redshift or other archival information. Due to its low X-ray flux, we do not consider it a statistically valid counterpart for \ic.

\subsubsection{2RXS J$174920.3+102127$}
2RXS J$174920.3+102127$ has no matching catalogue source within 0.25\, arcmin in the IR, optical, or UV. Despite its low flux it is detected with 35 photons at 6.98$\sigma$. We consider a galactic source to be the most likely explanation. An isolated neutron star or an obscured X-ray binary may produce X-rays without an optical detection though the X-ray detection could also have a large angular error.\\

With the exception of the star, 2RXS J$175239.5+102432$, none of the sources is bright enough in the X-ray band to match \wisea and a star is not an emitter of very high-energy neutrinos. We conclude that \wisea is the most plausible and only detected source that exhibits a strong X-ray flux.

\section{Summary and Conclusions}
\label{sec:conclusion}

We performed follow-up observations of \ic, a neutrino event with a high probability of a cosmic origin.
X-ray observations with \Swift/XRT revealed one X-ray bright source, 
\wisea, but the tiled observations did not cover the entire uncertainty region of the neutrino event. We investigate other known X-ray sources in the vicinity and find no other plausible X-ray bright counterpart.
We present a comprehensive multiwavelength investigation of \wisea. Optical spectroscopy is able to identify \wisea as an AGN, more specifically a Seyfert type 2 galaxy. It also allows us to provide a precise redshift, determined as $z=0.078435$ from multiple emission lines, including H$\alpha$, H$\beta$, and $[\ion{O}{iii}]$. Archival optical observations indicate a possibility for source confusion, which we are able to rule out, as the second object at a 5\,arcsec distance is identified as a foreground star. PanSTARRS observations are able to resolve the host galaxy of \wisea. GALFIT fitting finds S\'ersic indices $n\approx 2$, suggesting a late-type/spiral host galaxy.
We presented follow-up observations of \wisea in the radio band. We were able to determine it is a radio-quiet object, despite its detection in all four VLA bands. Unusually, we measure an unexplained core shift, indicating a relativistic outflow, potentially a weak jet. This cannot be confirmed robustly at this time due to the lack of high-resolution VLBI data.
We combine the multiwavelength data of \wisea into a SED, and use an empirical model to determine its integrated high-energy flux. This can be used to calculate an estimated neutrino flux. We estimate the total number of expected neutrinos from the source, and show that at its multiwavelength flux, this corresponds to a statistical probability between 13--23 per cent of detecting one neutrino from \wisea in the observed IceCube time period. 
Given the lack of other sources, \wisea remains a viable and plausible neutrino candidate counterpart source. We note that the potential presence of a jet is matching the previous detection of neutrinos from NGC\,1068, and may point to an emerging pattern of (jetted?) Seyfert galaxies as a contributor towards the observed flux of IceCube neutrinos.

\section*{Acknowledgements}
We thank the anonymous reviewer for their careful reading, which helped improve this paper.
We thank Joern Wilms, Elizabeth McGrath, and Dale Kocevski for their helpful comments.

F.M., N.S., A.B., and W.H. were supported by NNH20ZDA001N-NUSTAR through grant \#80NSSC22K1423. and NNH19ZDA001N-NUSTAR through grants \#80NSSC21K0056 and \#80NSSC21K0057. 
The work of KM is supported by the NSF Grant No.~AST-2308021.
This research has made use of a collection of ISIS functions (ISISscripts) provided by ECAP/Remeis observatory and MIT (http://www.sternwarte.uni-erlangen.de/isis/).\\

This research has made use of the NASA/IPAC Extragalactic Database, which is funded by the National Aeronautics and Space Administration and operated by the California Institute of Technology.
This work has made use of the SSDC Tools provided by the Italian Space Agency (ASI).
This research has made use of the SIMBAD database,
operated at CDS, Strasbourg, France.
This research has made use of "Aladin sky atlas" developed at CDS, Strasbourg Observatory, France.
This research has made use of the VizieR catalogue access tool, CDS,
 Strasbourg, France.
This work has made use of data from the European Space Agency (ESA) mission Gaia (https://www.cosmos.esa.int/gaia), processed by the Gaia Data Processing and Analysis Consortium (DPAC, https://www.cosmos.esa.int/web/gaia/dpac/consortium). Funding for the DPAC has been provided by national institutions, in particular the institutions participating in the Gaia Multilateral Agreement.
The Pan-STARRS1 Surveys (PS1) and the PS1 public science archive have been made possible through contributions by the Institute for Astronomy, the University of Hawaii, the Pan-STARRS Project Office, the Max-Planck Society and its participating institutes, the Max Planck Institute for Astronomy, Heidelberg and the Max Planck Institute for Extraterrestrial Physics, Garching, The Johns Hopkins University, Durham University, the University of Edinburgh, the Queen's University Belfast, the Harvard-Smithsonian Center for Astrophysics, the Las Cumbres Observatory Global Telescope Network Incorporated, the National Central University of Taiwan, the Space Telescope Science Institute, the National Aeronautics and Space Administration under Grant No. NNX08AR22G issued through the Planetary Science Division of the NASA Science Mission Directorate, the National Science Foundation Grant No. AST-1238877, the University of Maryland, Eotvos Lorand University (ELTE), the Los Alamos National Laboratory, and the Gordon and Betty Moore Foundation.
We acknowledge the usage of the HyperLeda database (http://leda.univ-lyon1.fr).

\section*{Data Availability}
\nus, \Swift, \Fermi, VLA data, Pan-STARRS images, SDSS releases, optical/IR fluxes (GALEX, USNO A2.0  2MASS), and the ROSAT survey are publicly available. HAWC and IceCube information has been obtained from the cited sources.

\bibliographystyle{mnras}
\bibliography{refs}

\bsp
\label{lastpage}
\end{document}